\documentclass[10pt]{article}
\usepackage[T1]{fontenc}
\usepackage{lmodern}
\usepackage{geometry}
\usepackage{amsmath,amssymb}
\usepackage{booktabs}
\usepackage{array}
\usepackage{graphicx}
\usepackage[numbers,sort&compress]{natbib}
\usepackage{float}
\usepackage[colorlinks=true,citecolor=blue,linkcolor=blue,urlcolor=blue]{hyperref}
\usepackage{xurl}
\usepackage{microtype}
\usepackage{authblk}

\title{Relational Hyperevent Stochastic Blockmodels for Temporal Hypergraphs}

\author[1, *]{Kazuki Nakajima}
\affil[1]{Tokyo Metropolitan University}
\affil[*]{Corresponding author: nakajima@tmu.ac.jp}

\begin{document}
\date{}
\maketitle

\begin{abstract}
In many complex systems, interactions involve more than two entities at once and unfold over time, which temporal hypergraphs naturally describe.
Relational hyperevent models (RHEMs) estimate how such higher-order interactions depend on earlier ones, for example, through triadic closure, the tendency of nodes that have interacted with the same third node to interact with each other.
Interacting entities may also share unrecorded contexts, such as school classes, and history effects estimated without these contexts may partly reflect them.
We propose the relational hyperevent stochastic blockmodel (RHE-SBM), which adds latent blocks of nodes estimated from the events to an RHEM, and use it to examine how history effects change when such blocks are taken into account.
In synthetic data with blocks but without triadic closure, the RHEM estimates an effect of triadic closure, whereas the RHE-SBM nearly recovers the true blocks and coefficients.
In many empirical data sets, the blocks significantly improve the prediction of later events, and the estimated effect of triadic closure becomes weaker, while most history effects keep their signs.
History effects estimated by RHEMs, in particular triadic closure, can thus partly reflect latent blocks, and we suggest comparing RHEMs with and without blocks before interpreting them.
\end{abstract}


\section{Introduction}
\label{sec:introduction}

Social, technological, and biological systems are often represented as networks, in which nodes represent the entities of a system and each edge represents an interaction between a pair of nodes.
Such networks are characterized by their structure, including degree distributions and community structure, and this structure affects dynamical processes on them, such as the spread of diseases and synchronization \citep{boccaletti2006, newman2018}.
Many systems have features that static networks of pairwise edges do not directly represent.
One is the timing of interactions, such as face-to-face contacts and e-mails, which temporal networks represent as time-stamped edges between pairs of nodes \citep{holme2012, masuda2016}.
Another is higher-order interactions, that is, interactions among more than two nodes at once, such as face-to-face contacts among several people, e-mails sent to multiple recipients, and papers with multiple authors \citep{battiston2020, benson2018, lerner2024}.
Aggregating interactions over time and projecting them onto pairs of nodes can obscure both the structure of a system and the dynamical processes on it \citep{holme2012, battiston2020}.

A temporal hypergraph represents both the timing of interactions and higher-order interactions as a sequence of time-stamped hyperedges, sets of two or more nodes \citep{battiston2020, benson2018, lerner2025}.
Analyses of temporal hypergraphs have found patterns in how groups form and recur: groups of three or four nodes are typically more likely to form when their pairs have interacted more often \citep{benson2018}, and recent hyperedges are repeated more often than older ones \citep{lee2021thyme}.
In human contact data, groups also recur in bursts and are more likely to persist the longer they have lasted \citep{cencetti2021, iacopini2024}, and group interactions show long-range temporal correlations within and across group sizes \citep{gallo2024}.
Models that generate hyperedges from the activity of nodes, in some cases with memory of earlier groups, reproduce temporal properties of empirical group interactions, such as long-tailed distributions of the times between events \citep{mancastroppa2025, mancastroppa2026, jo2026}.
Statistical models that describe each hyperedge given the earlier ones estimate from the events how the occurrence of a hyperedge depends on the history of interactions \citep{lerner2025}.

Relational hyperevent models (RHEMs) extend relational event models for time-stamped interactions between pairs of nodes \citep{butts2008, perry2013, bianchi2024} to events that may involve more than two nodes, each treated as a time-stamped hyperedge \citep{lerner2021, lerner2025}.
The rate of an event on each possible set of nodes depends on history statistics of the entire set, such as how often its subsets have co-occurred in earlier events \citep{lerner2021, lerner2023, lerner2025}.
RHEMs have been used to test and control for repetition, triadic closure, and other effects in meetings, e-mails, the coauthoring and citing of papers, and film production \citep{lerner2021, lerner2023, lerner2024, lerner2025, espinosarada2025, burgdorf2024}.
They have also been extended to random effects for school classes, for groups of students who gossip together, and for the students they gossip about \citep{poda2025}.
Another extension allows effects such as preferential attachment to differ between the research topics assigned to papers \citep{lerner2026}.
An RHEM estimates the effects of several history statistics in a single model, each adjusted for the others \citep{lerner2026}.
These history effects have been interpreted as tendencies in how sets of nodes come together: for example, a negative effect of triadic closure in coauthoring has been read as a sign of dense groups of nodes that do not merge over time or of nodes in stable broker positions \citep{lerner2024}.

Stochastic blockmodels are generative models of random graphs in which each node belongs to one of several blocks and the probability of an edge depends only on the blocks of its two nodes \citep{holland1983}.
When the blocks are treated as latent variables, these models can infer communities and other kinds of block structure from the observed edges \citep{nowicki2001, karrer2011}.
They have been extended to static hypergraphs \citep{shafiei2010, chodrow2021, contisciani2022, ruggeri2023, nakajima2025multiorder}, to dyadic temporal networks \citep{matias2017, schweinberger2020} and temporal hypergraphs \citep{zhu2025} observed at discrete times, and to dyadic relational events \citep{dubois2013, arastuie2020}.
Other latent terms in relational event models include random effects of nodes \citep{uzaheta2023, juozaitiene2024}, latent spaces \citep{artico2023}, latent classes of pairs of nodes \citep{lakdawala2026}, and, for e-mails with multiple recipients, latent factors \citep{mulder2024}.
Leaving such terms out can change the estimated history effects.
In directed dyadic relational event models, for example, ignoring the sender and receiver effects of nodes can induce ghost triadic effects \citep{juozaitiene2024}.
In meetings of a prime minister with cabinet ministers, committee memberships and other constraints on who attends could explain latent dense groups and might distort the history effects estimated by an RHEM if left out \citep{lerner2021}.
Shared foci of activity, such as workplaces and school classes, have also been argued to organize ties into clusters and to produce transitivity \citep{feld1981}.
If such foci are not recorded, the history effects of an RHEM, in particular that of triadic closure, may partly reflect the block structure that they induce in the events.

Here we ask whether, and for which history statistics, the coefficients of an RHEM change when block structure estimated from the events is added to it. 
To this end, we propose the relational hyperevent stochastic blockmodel (RHE-SBM), which adds to an RHEM the affinity between the latent blocks of two nodes, averaged over the pairs of nodes in a hyperedge.
The coefficients of the history statistics are shared by all pairs of blocks, and with a single block, the model reduces to an RHEM for undirected relational hyperevents.
We fit the model by joint or two-step estimation and select the number of blocks and the algorithm by predicting later events.
Where the selected model predicts the events of a held-out test period significantly better than the RHEM, we compare the coefficients of the history statistics between the two models.
We apply this procedure to synthetic data generated from the model with and without blocks and to ten empirical data sets.
In the synthetic data with blocks but without triadic closure, the RHEM gives a positive coefficient to triadic closure, whereas the RHE-SBM gives a coefficient close to its true value of zero on average.
In each of the seven empirical data sets in which the RHE-SBM predicts significantly better, the absolute value of the coefficient of triadic closure is smaller than under the RHEM.
The history effects estimated by the RHEM, in particular that of triadic closure, thus partly reflect block structure estimated from the events.

\section{Methods}
\label{sec:methods}

\subsection{Definitions and notation}
\label{sec:setting}

We consider a set of $N$ nodes, $\mathcal{V} = \{v_1, \dots, v_N\}$.
A hyperedge is a set $e \subseteq \mathcal{V}$ of nodes, and a relational hyperevent $(t, e)$ records that the nodes in $e$ are jointly involved in a single event at time $t \in \mathbb{R}$ \citep{lerner2021, lerner2025}. 
We consider only hyperedges of two or more nodes.
We observe a temporal hypergraph \citep{benson2018, lerner2025}: a sequence of $M$ relational hyperevents, or events for short, $(t_1, e_1), \dots, (t_M, e_M)$ ordered in time ($t_1 \le t_2 \le \dots \le t_M$).
Time stamps may be recorded at a coarse resolution, such as days, in which case several events share the same time stamp.
We call $s = |e|$ the size of a hyperedge $e$ and $s_m = |e_m|$ the size of the $m$th event.
We call an event of size two a dyadic relational event \citep{lerner2021, boschi2026}.
The same hyperedge may occur in more than one event (i.e., $e_m = e_{m'}$ is possible for $m \neq m'$).
We treat hyperevents as undirected (i.e., no node in a hyperedge plays a distinguished role, such as the sender of a message)~\citep{lerner2021, lerner2024}.
Each node becomes available at a time that we take as given, and only available nodes can take part in an event \citep{lerner2024, lerner2025}.
We denote by $\mathcal{V}_t$ the set of nodes that have become available at or before time $t$.

Given that an event of size $s$ occurs at time $t$, we model which of the $\binom{|\mathcal{V}_t|}{s}$ candidate hyperedges (i.e., sets of $s$ available nodes) is realized.
We take the timing of events and their sizes as given.
Taking hyperedge sizes as given is common in reference models for hypergraphs \citep{newman2001, chodrow2020, nakajima2022randomizing}.
Taking sizes as given also keeps the effects of interest from being confounded with the number of candidate hyperedges, which grows rapidly with the size as long as the size is much smaller than the number of available nodes \citep{lerner2024}.
This conditional formulation, which is also used in models for dyadic relational events and relational hyperevents \citep{butts2008, lerner2023}, focuses the model on which sets of nodes are involved together.

Throughout, every statistic of a candidate hyperedge at time $t$ is computed from the history $\mathcal{H}_t$ alone.
The history is the sequence of the earlier events, $(t_m, e_m)$ for all $m$ with $t_m < t$.
In particular, events that share a time stamp do not enter each other's history, and we assume that their hyperedges are conditionally independent of each other given the earlier history \citep{lerner2025}.

\subsection{Relational Hyperevent Stochastic Blockmodel (RHE-SBM)}
\label{sec:model}

By extending a stochastic blockmodel for dyadic relational events \citep{dubois2013} to the case of relational hyperevents, we propose a relational hyperevent stochastic blockmodel (RHE-SBM) for temporal hypergraphs.
We assume that each node $v_i \in \mathcal{V}$ belongs to one of $K$ latent blocks and that its block label $z_i \in \{1, \dots, K\}$ does not change over time.
The affinity between blocks is given by a symmetric matrix $\mathbf{B} \in \mathbb{R}^{K \times K}$.
We write $\mathbf{z} = (z_1, \dots, z_N)^\top \in \{1, \dots, K\}^N$ for the vector of block labels.
Given that an event of size $s$ occurs at time $t$, we assume that the probability that the realized hyperedge is $e$ takes the conditional-logit form \citep{mcfadden1974, butts2008}:
\begin{equation}
\Pr(e \mid t, s, \mathcal{H}_t) \;=\; \frac{\exp\{u(e, t)\}}{\sum_{e' \in \mathcal{R}(t,s)} \exp\{u(e', t)\}},
\label{eq:choice}
\end{equation}
where $\mathcal{R}(t, s) = \{e' \subseteq \mathcal{V}_t : |e'| = s\}$ is the set of all candidate hyperedges of size $s$ that could have occurred at time $t$, and we define $u(e, t)$ as
\begin{equation}
u(e, t) \;=\; \binom{s}{2}^{-1} \!\!\sum_{i < j \,:\, v_i, v_j \in e}\! B_{z_i z_j} \;+\; \boldsymbol{\beta}^\top \mathbf{x}(e, t).
\label{eq:predictor}
\end{equation}
The first term of Eq.~\eqref{eq:predictor}, which we call the block term, is the average block affinity over the $\binom{s}{2}$ pairs of nodes in $e$.
In the second term, $\mathbf{x}(e, t) \in \mathbb{R}^{d_{\mathbf{x}}}$ is a vector of $d_{\mathbf{x}}$ time-varying statistics of $e$ computed from the history $\mathcal{H}_t$, and $\boldsymbol{\beta} \in \mathbb{R}^{d_{\mathbf{x}}}$ is a vector of coefficients with one entry per statistic.
Holding $\mathbf{x}(e, t)$ fixed, a larger $B_{kk'}$ raises the probability of hyperedges that contain many pairs of nodes from blocks $k$ and $k'$, relative to hyperedges that contain few such pairs.

We add two notes on the block term.
First, adding a constant $c$ to all entries of $\mathbf{B}$ adds $c$ to $u(e, t)$ for every candidate hyperedge, and the constant cancels in Eq.~\eqref{eq:choice}.
Only differences between entries of $\mathbf{B}$ are therefore identified.
Second, we average the block affinities over the $\binom{s}{2}$ pairs of nodes in $e$.
The block term then stays within the range of the entries of $\mathbf{B}$ for events of any size.

Equation~\eqref{eq:choice} can also be derived from an event intensity, as in relational event models \citep{butts2008, lerner2023}.
Suppose that each set $e \subseteq \mathcal{V}_t$ of two or more nodes occurs as a hyperedge at time $t$ with intensity,
\begin{equation}
\lambda(e, t) \;=\; \lambda_0(t, |e|)\, \exp\{u(e, t)\},
\label{eq:intensity}
\end{equation}
where $\lambda_0(t, s)$ is an unspecified baseline intensity that depends only on time and size, and $\exp\{u(e, t)\}$ is the relative rate of $e$ \citep{lerner2024}.
Given that an event of size $s$ occurs at time $t$, the probability that it is $e$ equals $\lambda(e, t) / \sum_{e' \in \mathcal{R}(t,s)} \lambda(e', t)$, in which $\lambda_0(t, s)$ cancels and Eq.~\eqref{eq:choice} remains.
In the terminology of event-history analysis, $\mathcal{R}(t, s)$ is the risk set \citep{cox1972}.

Given the history, the hyperedge of each event is drawn according to Eq.~\eqref{eq:choice} and then becomes part of the history of later events \citep{lerner2025}.
Together with the conditional independence of events that share a time stamp, this gives the probability of the observed sequence of hyperedges, given the times and sizes of the events, as
\begin{align}
L(\mathbf{z}, \mathbf{B}, \boldsymbol{\beta}) \;&=\; \prod_{m=1}^{M} \Pr(e_m \mid t_m, s_m, \mathcal{H}_{t_m}),
\label{eq:likelihood}
\end{align}
which we regard as the likelihood of $\mathbf{z}$, $\mathbf{B}$, and $\boldsymbol{\beta}$.
When no two events share a time stamp, this is also the partial likelihood of the intensity in Eq.~\eqref{eq:intensity} \citep{cox1972, cox1975, lerner2025}.

Two special cases connect the model to existing models.
First, when all events are of size 2, the block term is the single affinity $B_{z_i z_j}$ of the two nodes, and the model is an undirected counterpart of a stochastic blockmodel for dyadic relational events \citep{dubois2013}.
In that model \citep{dubois2013}, the analogue of Eq.~\eqref{eq:predictor} is $B_{z_i z_j} + \boldsymbol{\beta}_{z_i z_j}^\top \mathbf{x}(e, t)$, in which both the intercept $B_{z_i z_j}$ and the coefficient vector $\boldsymbol{\beta}_{z_i z_j} \in \mathbb{R}^{d_{\mathbf{x}}}$ depend on the pair of blocks.
In our model, only the intercept depends on the pair of blocks, and the coefficient vector $\boldsymbol{\beta}$ is shared by all pairs of blocks.
Second, for $K = 1$, the block term equals $B_{11}$ for every candidate hyperedge and cancels, and the model reduces to an undirected relational hyperevent model (RHEM) driven by history statistics alone \citep{lerner2021, lerner2025}.
Comparing the model with $K = 1$ and with $K \geq 2$ therefore asks whether latent blocks explain which sets of nodes are involved together beyond what the history statistics explain.

\subsection{Inference}
\label{sec:inference}

Fitting the model requires the likelihood in Eq.~\eqref{eq:likelihood}, each factor of which has a denominator that sums over the $\binom{|\mathcal{V}_{t_m}|}{s_m}$ candidate hyperedges in $\mathcal{R}(t_m, s_m)$.
This number can be huge for empirical data.
Instead of computing these sums exactly, we adopt nested case-control sampling \citep{borgan1995}, which has been used in models for dyadic relational events and relational hyperevents \citep{lerner2020, lerner2023, lerner2024}.
Specifically, for each observed event $(t_m, e_m)$, called a case, we draw $q$ candidate hyperedges $e_m^{(1)}, \dots, e_m^{(q)}$, called controls, uniformly at random without replacement from $\mathcal{R}(t_m, s_m) \setminus \{e_m\}$, and write $\tilde{\mathcal{R}}_m = \{e_m^{(0)}, e_m^{(1)}, \dots, e_m^{(q)}\}$ for the sampled risk set, where $e_m^{(0)} = e_m$.
Because $\tilde{\mathcal{R}}_m$ consists of the observed hyperedge and a uniformly random set of $q$ of the other $|\mathcal{R}(t_m, s_m)| - 1$ candidate hyperedges, the probability of drawing $\tilde{\mathcal{R}}_m$ is $\binom{|\mathcal{R}(t_m, s_m)| - 1}{q}^{-1}$ whichever of its members is the observed hyperedge.
Given $\tilde{\mathcal{R}}_m$, the probability that the observed hyperedge is $e_m$ therefore follows from Eq.~\eqref{eq:choice} by Bayes' rule as
\begin{align}
\Pr(e_m \mid t_m, s_m, \mathcal{H}_{t_m}, \tilde{\mathcal{R}}_m) 
\;&=\; \frac{\Pr(e_m \mid t_m, s_m, \mathcal{H}_{t_m}) \Pr(\tilde{\mathcal{R}}_m \mid e_m, t_m, s_m, \mathcal{H}_{t_m})}{\sum_{j=0}^q \Pr(e_m^{(j)} \mid t_m, s_m, \mathcal{H}_{t_m}) \Pr(\tilde{\mathcal{R}}_{m} \mid e_m^{(j)}, t_m, s_m, \mathcal{H}_{t_m})} \nonumber \\
\;&=\; \frac{\Pr(e_m \mid t_m, s_m, \mathcal{H}_{t_m})}{\sum_{j=0}^q \Pr(e_m^{(j)} \mid t_m, s_m, \mathcal{H}_{t_m})} \nonumber \\
\;&=\; \frac{\exp\{u(e_m, t_m)\}}{\sum_{j=0}^q \exp\{u(e_m^{(j)}, t_m)\}},
\label{eq:sampled_choice}
\end{align}
where the sampling probabilities, which are equal for all members of $\tilde{\mathcal{R}}_m$, cancel in the second equality, and the denominator of Eq.~\eqref{eq:choice} cancels in the third \citep{borgan1995}.
Replacing each factor of Eq.~\eqref{eq:likelihood} by Eq.~\eqref{eq:sampled_choice} and taking the logarithm gives
\begin{equation}
\ell(\mathbf{z}, \mathbf{B}, \boldsymbol{\beta}) \;=\; \sum_{m=1}^{M} \Bigl[\, u(e_m, t_m) \;-\; \log \sum_{j=0}^{q} \exp\{u(e_m^{(j)}, t_m)\} \,\Bigr],
\label{eq:sampled}
\end{equation}
which, when no two events share a time stamp, is the logarithm of the corresponding partial likelihood under nested case-control sampling and can be maximized like an ordinary log-likelihood \citep{borgan1995}.
We use $q = 20$ controls per event in all analyses, and the same controls for all models fitted to the same events.

Maximizing Eq.~\eqref{eq:sampled} alone can drive entries of $\mathbf{B}$ to minus infinity.
This happens, for example, when no observed hyperedge $e_m$ contains a pair of nodes with block labels $k$ and $k'$, whereas some controls do.
Decreasing $B_{kk'}$ then lowers $u(e, t_m)$ of these controls and leaves that of every observed hyperedge unchanged, and Eq.~\eqref{eq:sampled} keeps increasing with no finite maximizer.
This is a form of separation in logistic regression, in which a linear combination of the covariates perfectly predicts some of the outcomes \citep{gelman2008}.
To address this, we place independent normal priors with mean zero and standard deviation $\sigma_{\mathbf{B}}$ on the entries $B_{kk'}$ for $k \le k'$ and, for numerical stability, nearly flat normal priors with mean zero and standard deviation $\sigma_{\boldsymbol{\beta}} = 10^{3}$ on the entries of $\boldsymbol{\beta}$.
Normal priors on block-specific parameters are also used in a blockmodel for dyadic relational events \citep{dubois2013}.
Up to constants, the logarithms of the prior densities of $\mathbf{B}$ and $\boldsymbol{\beta}$ are $-\sum_{k \le k'} B_{kk'}^2/(2\sigma_{\mathbf{B}}^2)$ and $-\boldsymbol{\beta}^\top\boldsymbol{\beta}/(2\sigma_{\boldsymbol{\beta}}^2)$.
Adding them to Eq.~\eqref{eq:sampled}, we maximize the penalized log-likelihood
\begin{equation}
\ell(\mathbf{z}, \mathbf{B}, \boldsymbol{\beta}) \;-\; \frac{1}{2\sigma_{\mathbf{B}}^2} \sum_{k \le k'} B_{kk'}^2 \;-\; \frac{1}{2\sigma_{\boldsymbol{\beta}}^2}\, \boldsymbol{\beta}^\top \boldsymbol{\beta} .
\label{eq:objective}
\end{equation}
The maximizer of Eq.~\eqref{eq:objective} is thus the posterior mode when $\exp\{\ell(\mathbf{z}, \mathbf{B}, \boldsymbol{\beta})\}$ is treated as the likelihood and $\mathbf{z}$ has a uniform prior \citep{gelman2008}.
Each entry $B_{kk'}$ multiplies the proportion of pairs of nodes in $e$ with block labels $k$ and $k'$, which lies between zero and one.
We therefore set $\sigma_{\mathbf{B}} = 2.5$, the default scale for the coefficients of binary inputs in logistic regression \citep{gelman2008}, although we use a normal rather than a Cauchy distribution.
As with Eq.~\eqref{eq:choice}, adding the same constant to all entries of $\mathbf{B}$ does not change Eq.~\eqref{eq:sampled}.
Because this shift changes only the prior, the entries $B_{kk'}$ for $k \le k'$ average to zero at the maximizer of Eq.~\eqref{eq:objective}.

We treat the block labels $\mathbf{z}$ as unknown parameters and maximize Eq.~\eqref{eq:objective} jointly over $\mathbf{z}$ and $(\mathbf{B}, \boldsymbol{\beta})$, which we call joint estimation.
Starting from initial block labels, we alternate between two steps:
\begin{enumerate}
\item With $\mathbf{z}$ fixed, we maximize Eq.~\eqref{eq:objective} over $(\mathbf{B}, \boldsymbol{\beta})$ by Newton iterations.
\item With $(\mathbf{B}, \boldsymbol{\beta})$ fixed, we update the block label of each node in turn to the value that maximizes Eq.~\eqref{eq:objective}, holding the block labels of all other nodes fixed.
\end{enumerate}
The two steps alternate until Step~2 changes no block label and one iteration of the alternation increases Eq.~\eqref{eq:objective} by less than $10^{-9}$ times its absolute value, or until 1000 iterations have been run.
Neither step decreases Eq.~\eqref{eq:objective}, and when the alternation stops before 1000 iterations, no change in the block label of a single node, with $(\mathbf{B}, \boldsymbol{\beta})$ fixed, can increase Eq.~\eqref{eq:objective} by more than $10^{-9}$.
In all our fits, the alternation stopped within 40 iterations.
Because the block labels at which the alternation stops need not give a global maximum, we run the alternation from $n_{\mathrm{init}}$ initializations, one obtained by spectral clustering and $n_{\mathrm{init}} - 1$ drawn uniformly at random, and retain the solution with the highest value of Eq.~\eqref{eq:objective}.
Unless stated otherwise, we set $n_{\mathrm{init}} = 10$.

\subsubsection{Updating $\mathbf{B}$ and $\boldsymbol{\beta}$}
With the block labels fixed, let $p_{kk'}(e)$ be the proportion of the pairs of nodes in $e$ whose block labels are $k$ and $k'$, for $k \le k'$.
The block term of Eq.~\eqref{eq:predictor} is then $\sum_{k \le k'} B_{kk'}\, p_{kk'}(e)$, a linear function of the entries $B_{kk'}$.
Equation~\eqref{eq:sampled} is therefore the log-likelihood of a conditional logit model \citep{mcfadden1974} in which each event is a choice of one of the $q + 1$ members of $\tilde{\mathcal{R}}_m$.
The covariates of a member $e$ are $p_{kk'}(e)$ for $k \le k'$ and $\mathbf{x}(e, t_m)$, and the coefficients are $B_{kk'}$ for $k \le k'$ and $\boldsymbol{\beta}$.
This connection has also been noted for dyadic relational event and relational hyperevent models \citep{dubois2013, lerner2025}.

The log-likelihood of a conditional logit model is concave in its coefficients \citep{mcfadden1974}, and the normal priors add a strictly concave quadratic function of them.
For any given block labels, Eq.~\eqref{eq:objective} is therefore strongly concave in these coefficients and has exactly one maximizer over $(\mathbf{B}, \boldsymbol{\beta})$.
We compute this maximizer by Newton's method with a backtracking line search \citep{boyd2004}, using the gradient and Hessian of the conditional logit model \citep{train2009}.
We stop when the Newton decrement indicates that Eq.~\eqref{eq:objective} can increase by less than $10^{-12}$ times its absolute value \citep{boyd2004}, or after 100 Newton steps.

\subsubsection{Updating $\mathbf{z}$}

We update the block labels by iterated conditional modes \citep{besag1986}.
We visit the nodes in sweeps, each of which passes over all nodes in a new random order.
For node $v_i$, we compare the values of Eq.~\eqref{eq:objective} for every block label $z_i \in \{1, \dots, K\}$ and change $z_i$ to the block label with the largest value if this increases Eq.~\eqref{eq:objective} by more than $10^{-9}$.
Because the penalty in Eq.~\eqref{eq:objective} does not depend on $\mathbf{z}$, this amounts to maximizing Eq.~\eqref{eq:sampled}.
The step ends when a sweep changes no block label or after 20 sweeps, and in either case Step~1 is run again unless the stopping rule above is met.

Recomputing $u(e, t)$ by Eq.~\eqref{eq:predictor} for each possible block label of $v_i$ would sum the block affinities over all $\binom{s}{2}$ pairs of nodes in $e$, for every member $e$ of the sampled risk sets with $v_i \in e$.
We instead compute only the change in $u(e, t)$.
Moving $v_i$ from block $a$ to block $k$ changes the block affinity of each pair of $v_i$ and another node of $e$ with block label $c$ from $B_{ac}$ to $B_{kc}$, and leaves all other pairs unchanged.
According to Eq.~\eqref{eq:predictor}, $u(e, t)$ of a hyperedge $e$ that contains $v_i$ therefore changes by
\begin{equation}
\Delta u_k(e) \;=\; \binom{s}{2}^{-1} \sum_{c=1}^{K} n_c \,\bigl(B_{kc} - B_{ac}\bigr),
\label{eq:delta}
\end{equation}
where $n_c$ is the number of nodes of $e$ other than $v_i$ with block label $c$.
The change in Eq.~\eqref{eq:sampled} then follows by updating its terms for the sampled risk sets in which $v_i$ appears.
For every member of the sampled risk sets, we keep the number of its nodes in each block and update these numbers whenever a block label changes.
Equation~\eqref{eq:delta} then gives the changes for all $K$ possible block labels of $v_i$ by a single product of $\mathbf{B}$ and $(n_1, \dots, n_K)^\top$ for each member that contains $v_i$.
We also skip $v_i$ if it has been evaluated earlier in the current run of Step~2 and no node in the sampled risk sets in which $v_i$ appears has changed its block label since its last evaluation.
Because $(\mathbf{B}, \boldsymbol{\beta})$ is fixed within Step~2 and $z_i$ enters Eq.~\eqref{eq:sampled} only through the terms of these sampled risk sets, evaluating $v_i$ again would keep its block label.

\subsubsection{Initialization of $\mathbf{B}$, $\boldsymbol{\beta}$, and $\mathbf{z}$}
\label{sec:init}

We start the alternation from $\mathbf{B} = \mathbf{0}$ and $\boldsymbol{\beta} = \mathbf{0}$.
In $n_{\mathrm{init}} - 1$ of the initializations, we draw each block label uniformly from $\{1, \dots, K\}$, and in the remaining one, we obtain $\mathbf{z}$ by spectral clustering as follows.

The spectral initialization of $\mathbf{z}$ uses the weighted co-occurrence matrix $\mathbf{W} \in \mathbb{R}^{N \times N}$ of the events to which the model is fitted and all earlier events, where each event $(t_m, e_m)$ adds $1/(s_m - 1)$ to $W_{ij}$ and $W_{ji}$ for every pair of nodes $v_i$ and $v_j$ in $e_m$.
Let $\mathbf{D} \in \mathbb{R}^{N \times N}$ be the diagonal matrix of the row sums of $\mathbf{W}$, with the diagonal entry set to one for nodes that appear in none of these events.
Let the columns of $\mathbf{U} \in \mathbb{R}^{N \times K}$ be orthonormal eigenvectors associated with the $K$ largest eigenvalues of the normalized matrix $\mathbf{D}^{-1/2} \mathbf{W} \mathbf{D}^{-1/2}$, whose $(i, j)$ entry is $W_{ij} / \sqrt{D_{ii} D_{jj}}$.
Let $\mathbf{u}_i^\top$ be the $i$th row of $\mathbf{U}$, which places node $v_i$ in $K$ dimensions.
Suppose that every block contains a node that appears in these events, that the nodes of each block that appear in these events are connected through co-occurrences, and that pairs of nodes in different blocks never co-occur.
Then, for any two nodes $v_i$ and $v_j$ that appear in these events, $\mathbf{u}_i$ and $\mathbf{u}_j$ point in the same direction if the nodes belong to the same block and are orthogonal otherwise \citep{damle2019}.

We select $K$ representative nodes $v_{c_1}, \dots, v_{c_K}$ one at a time by QR factorization of $\mathbf{U}^\top$ with column pivoting \citep{damle2019}.
The first, $v_{c_1}$, is the node $v_i$ with the largest Euclidean norm $\|\mathbf{u}_i\|$.
Each subsequent $v_{c_k}$ is the node $v_i$ with the largest
\begin{align}
\min_{a_1, \dots, a_{k-1} \in \mathbb{R}} \Bigl\| \mathbf{u}_i - \sum_{k'=1}^{k-1} a_{k'}\, \mathbf{u}_{c_{k'}} \Bigr\|, \label{eq:qr_dist}
\end{align}
which is the distance between $\mathbf{u}_i$ and the subspace spanned by $\mathbf{u}_{c_1}, \dots, \mathbf{u}_{c_{k-1}}$.
Because $\mathbf{u}_{c_1}, \dots, \mathbf{u}_{c_K}$ need not be orthonormal, we then take the orthogonal matrix $\mathbf{O} \in \mathbb{R}^{K \times K}$ closest to the matrix $[\mathbf{u}_{c_1} \cdots \mathbf{u}_{c_K}]$, which is the orthogonal factor of its polar factorization.
Taking the $k$th column of $\mathbf{O}$ as the axis of block $k$, we assign node $v_i$ to the block along whose axis $\mathbf{u}_i$ has the largest absolute coordinate, that is, to block $\arg\max_{k} |(\mathbf{O}^\top \mathbf{u}_i)_k|$.
A node that appears in none of these events has a zero row in $\mathbf{W}$ and is assigned to block~1.

\subsubsection{Alternative algorithm: two-step estimation}

We also consider an alternative algorithm, which we call two-step estimation.
It fixes $\mathbf{z}$ at the block labels given by the spectral clustering used for initialization and maximizes Eq.~\eqref{eq:objective} over $(\mathbf{B}, \boldsymbol{\beta})$ by Step~1 alone.
A similar two-step approach is used to fit a model for dyadic relational events~\citep{arastuie2020}.
The same update of $(\mathbf{B}, \boldsymbol{\beta})$ can also be applied with $\mathbf{z}$ fixed at groups of nodes that are recorded independently of the events, such as the classes of the students in a school \citep{mastrandrea2015}, with $K$ equal to the number of groups.

\subsection{History statistics}
\label{sec:statistics}

For $\mathbf{x}(e, t)$, we take all the statistics without node attributes in the largest model fitted in Ref.~\citep{lerner2025}: subset repetition of orders one to three, triadic closure, and degree assortativity of orders one and two.
We also take a statistic for the repetition of the same node set \citep{lerner2021}, which we call set repetition, and add two statistics of our own, pair recency and log degree.
Table~\ref{tab:statistics} lists all nine statistics in three groups: repetition, activity, and structure.
Most of the statistics are built from the prior degree of a set of nodes $\mathcal{A} \subseteq \mathcal{V}$, $\deg(\mathcal{A}, t) = |\{m : t_m < t,\ \mathcal{A} \subseteq e_m\}|$, which is the number of earlier events that contain all nodes of $\mathcal{A}$, and from the decayed prior degree \citep{lerner2021, lerner2025},
\begin{equation}
\deg_h(\mathcal{A}, t) \;=\; \sum_{m :\, t_m < t,\ \mathcal{A} \subseteq e_m} \exp\!\Bigl\{-\frac{(t - t_m) \log 2}{h}\Bigr\},
\label{eq:degree}
\end{equation}
where the weight of each earlier event halves with every $h$ of the elapsed time $t - t_m$, and the half-life $h$ is measured in the same unit as $t$ \citep{brandes2009}.
As $h \to \infty$, $\deg_h(\mathcal{A}, t)$ approaches $\deg(\mathcal{A}, t)$.
We select the half-life $h$, which sets the time scale of the history, for given data by how well the model predicts the hyperedges of later events.

The \emph{repetition} statistics measure how often or how recently the nodes in $e$ have been jointly involved in earlier events.
Set repetition counts the earlier events on exactly the node set $e$, with the same weights as in Eq.~\eqref{eq:degree} \citep{lerner2021}:
\begin{equation}
\mathrm{setrep}_h(e, t) \;=\; \sum_{m :\, t_m < t,\ e_m = e} \exp\!\Bigl\{-\frac{(t - t_m) \log 2}{h}\Bigr\}.
\label{eq:setrep}
\end{equation}
Subset repetition of order $r$ sums the prior degrees of the subsets of $e$ with $r$ nodes \citep{lerner2025}:
\begin{equation}
\mathrm{subrep}^{(r)}(e, t) \;=\; \sum_{\mathcal{A} \subseteq e,\ |\mathcal{A}| = r} \deg(\mathcal{A}, t).
\label{eq:subrep}
\end{equation}
For $r = 1$, subset repetition measures the activity of the individual nodes in $e$ rather than repetition.
Subset repetition counts how often subsets of $e$ have been contained in earlier events, and an event long ago adds as much to these counts as a recent one.
In relational event models, by contrast, a recently seen contact can be more salient than one seen long ago \citep{butts2008}.
We therefore introduce pair recency, which measures how recently each pair of nodes in $e$ last co-occurred, regardless of how often:
\begin{equation}
\mathrm{recency}_h(e, t) \;=\; \binom{s}{2}^{-1} \!\!\sum_{i < j \,:\, v_i, v_j \in e}\! \exp\!\Bigl\{-\frac{\bigl(t - t^{\mathrm{last}}_{ij}(t)\bigr) \log 2}{h}\Bigr\},
\label{eq:recency}
\end{equation}
where $t^{\mathrm{last}}_{ij}(t)$ is the time of the last event before $t$ that contains both $v_i$ and $v_j$, and the term for $v_i$ and $v_j$ is zero if there is no such event.
Pair recency lies between zero and one for every size, and for $h = \infty$ it equals the fraction of pairs of nodes in $e$ that have co-occurred before $t$.
We include the repetition statistics because repeated co-occurrences alone can reinforce densely connected groups of nodes \citep{lerner2021}, and a blockmodel without them may report such groups as blocks.

The \emph{activity} statistics measure how active the nodes in $e$ have been in earlier events.
The first is subset repetition of order one \citep{lerner2025},
\begin{equation}
\mathrm{subrep}^{(1)}(e, t) \;=\; \sum_{v_i \in e} \deg(\{v_i\}, t).
\label{eq:subrep_one}
\end{equation}
Because node degrees can be heavy-tailed \citep{barabasi1999}, this sum is dominated by the few most active nodes, and it does not reflect how recently the nodes were active.
We therefore introduce log degree,
\begin{equation}
\mathrm{logdeg}_h(e, t) \;=\; \frac{1}{s} \sum_{v_i \in e} \log\bigl\{1 + \deg_h(\{v_i\}, t)\bigr\},
\label{eq:logdeg}
\end{equation}
which averages over the nodes in $e$ the logarithm of one plus their decayed prior degrees in Eq.~\eqref{eq:degree}.
A similar statistic without the logarithm, the average decayed number of prior papers of the authors of a paper, has been used after a square-root transformation \citep{lerner2024}.
We include the activity statistics because a blockmodel without them may form blocks that separate active nodes from inactive ones \citep{karrer2011}.

The \emph{structure} statistics measure how strongly the pairs of nodes in $e$ are connected through third nodes in earlier events, and how similar the prior degrees of the subsets of $e$ are.
Triadic closure counts, for each pair of nodes $v_i, v_j$ in $e$, the third nodes $v$ that have co-occurred with each of them before, possibly in different events \citep{lerner2025}:
\begin{equation}
\mathrm{closure}(e, t) \;=\; \sum_{i < j \,:\, v_i, v_j \in e} \; \sum_{v \in \mathcal{V} \setminus \{v_i, v_j\}} \min\bigl\{\deg(\{v_i, v\}, t),\ \deg(\{v_j, v\}, t)\bigr\}.
\label{eq:closure}
\end{equation}
Each third node is weighted by the smaller of the prior degrees of the pairs $\{v_i, v\}$ and $\{v_j, v\}$, and it need not belong to $e$.
Triadic closure can therefore be positive even if no two nodes in $e$ have co-occurred before, in which case subset repetition of orders two and three is zero.
Degree assortativity of order $r$ measures how similar the prior degrees of the subsets of $e$ with $r$ nodes are \citep{lerner2025}:
\begin{equation}
\mathrm{assort}^{(r)}(e, t) \;=\; -\sum_{\{\mathcal{A}, \mathcal{A}'\} \in \binom{\binom{e}{r}}{2}} \bigl|\deg(\mathcal{A}, t) - \deg(\mathcal{A}', t)\bigr|,
\label{eq:assort}
\end{equation}
where $\binom{e}{r}$ is the set of subsets of $e$ with $r$ nodes, and the sum runs over all pairs of distinct subsets in it.
For $r = 1$, it compares the prior degrees of the nodes in $e$, and for $r = 2$, the numbers of earlier co-occurrences of the pairs of nodes in $e$.
Because of the minus sign, $\mathrm{assort}^{(r)}(e, t)$ is at most zero and increases as the prior degrees of these subsets become more similar.
It equals zero if these degrees are all equal, or if $e$ has exactly $r$ nodes and hence a single subset with $r$ nodes.
We include triadic closure because it can be confused with block structure.
A preference for co-occurrence within blocks can by itself produce many closed triads, and a model without blocks may attribute them to triadic closure \citep{peixoto2022}.

Subset repetition of orders one to three (Eqs.~\eqref{eq:subrep} and \eqref{eq:subrep_one}), triadic closure (Eq.~\eqref{eq:closure}), and degree assortativity of orders one and two (Eq.~\eqref{eq:assort}) sum over subsets of $e$, and the number of terms in each sum grows with the size $s$.
We enter each of these six statistics into $\mathbf{x}(e, t)$ as $\operatorname{sign}(y) \log(1 + |y|)$, where $y$ is its value and $\operatorname{sign}(y) \in \{-1, 0, 1\}$ is its sign, and the other three statistics as they are.
With $K = 1$, the model is a relational hyperevent model \citep{lerner2025} with these statistics on this logarithmic scale.
The logarithm limits the large values that these sums take in events of large size.
For the non-negative statistics of relational event models, a square-root transformation has been reported to stabilize the fit only partially \citep{boschi2026}.

We compute the nine statistics in Table~\ref{tab:statistics} from the earlier events alone.
In the RHE-SBM, $\mathbf{x}(e, t)$ contains these nine statistics.

\begin{table}[t]
\centering
\renewcommand{\arraystretch}{1.25}
\caption{
History statistics in $\mathbf{x}(e, t)$ used for every data set, for a candidate hyperedge $e$ at time $t$.
}
\vspace{1\baselineskip}
\label{tab:statistics}
\begin{tabular}{@{}lp{9.6cm}cc@{}}
\toprule
Statistic & Description & Eq. & Decay \\
\midrule
\multicolumn{4}{@{}l}{\emph{Repetition}} \\
$\mathrm{setrep}_h(e, t)$ & Decayed number of earlier events on exactly the node set $e$ & \eqref{eq:setrep} & yes \\
$\mathrm{subrep}^{(2)}(e, t)$ & Sum of the prior degrees of the pairs in $e$ & \eqref{eq:subrep} & no \\
$\mathrm{subrep}^{(3)}(e, t)$ & Sum of the prior degrees of the sets of three nodes in $e$ & \eqref{eq:subrep} & no \\
$\mathrm{recency}_h(e, t)$ & Mean over the pairs in $e$ of the decay weight of their last co-occurrence & \eqref{eq:recency} & yes \\
\addlinespace
\multicolumn{4}{@{}l}{\emph{Activity}} \\
$\mathrm{subrep}^{(1)}(e, t)$ & Sum of the prior degrees of the nodes in $e$ & \eqref{eq:subrep_one} & no \\
$\mathrm{logdeg}_h(e, t)$ & Mean over the nodes in $e$ of the logarithm of one plus the decayed prior degree & \eqref{eq:logdeg} & yes \\
\addlinespace
\multicolumn{4}{@{}l}{\emph{Structure}} \\
$\mathrm{closure}(e, t)$ & Sum over the pairs $\{v_i, v_j\}$ in $e$ and the third nodes $v$ of the smaller of the prior degrees of $\{v_i, v\}$ and $\{v_j, v\}$ & \eqref{eq:closure} & no \\
$\mathrm{assort}^{(1)}(e, t)$ & Negative sum of the absolute differences between the prior degrees of the nodes in $e$ & \eqref{eq:assort} & no \\
$\mathrm{assort}^{(2)}(e, t)$ & Negative sum of the absolute differences between the prior degrees of the pairs in $e$ & \eqref{eq:assort} & no \\
\bottomrule
\end{tabular}
\end{table}

\subsection{Model selection and assessment}
\label{sec:protocol}

We compare models by how well they predict which set of nodes is involved in each event that occurs after those used to fit them.

\subsubsection{Splitting the events}
\label{sec:periods}

We divide the observed events $(t_1, e_1), \dots, (t_M, e_M)$ into four consecutive periods: burn-in, training, validation, and test.
Each period consists of whole units of time, such as days or months, and we choose the unit and the length of the burn-in period for each data set.
The test period is the last unit of the data, the validation period consists of the two units before it, the burn-in period consists of the first units of the data, and the training period consists of the units in between.

The events of the burn-in period enter only the history: they contribute to the statistics of later events and to the spectral initialization, but they are not cases in Eq.~\eqref{eq:sampled}, because the data record few earlier events from which to compute their statistics.
The events of the training period are the cases to which the models are fitted.
We use the events of the validation period to select $h$, $K$, and the algorithm, and the events of the test period, which these choices do not use, to assess the selected model.

We predict the events of each of the two validation units with models fitted to the events before that unit, with the sum over $m$ in Eq.~\eqref{eq:sampled} running from the start of the training period to the end of the preceding unit.
The models for the second unit are thus fitted to the events of the first unit as well, as in rolling-origin evaluation \citep{tashman2000}.

\subsubsection{Held-out log-likelihood}
\label{sec:heldout}

Let $\mathcal{M}$ be the set of indices of the events in the two units of the validation period.
We predict each of these events with the model fitted to the events before its unit.
For each $m \in \mathcal{M}$, we draw $q$ controls $e_m^{(1)}, \dots, e_m^{(q)}$ in the same way as in Section~\ref{sec:inference} and set $e_m^{(0)} = e_m$.
We use the same controls for all models that we compare.
For each of these events, we compute the term of Eq.~\eqref{eq:sampled} at the fitted values of $\mathbf{z}$, $\mathbf{B}$, and $\boldsymbol{\beta}$, with the statistics computed from the history $\mathcal{H}_{t_m}$, that is, from all events before $t_m$, including the earlier events of the validation period,
\begin{equation}
\ell_m \;=\; u(e_m, t_m) \;-\; \log \sum_{j=0}^{q} \exp\{u(e_m^{(j)}, t_m)\},
\label{eq:heldout}
\end{equation}
and define the held-out log-likelihood as the mean $\bar{\ell} =  \sum_{m \in \mathcal{M}} \ell_m / |\mathcal{M}|$.
Because each event is compared with $q$ controls rather than with all candidate hyperedges in $\mathcal{R}(t_m, s_m)$, $\bar{\ell}$ and its differences between models depend on $q$.
To compare the model with $K$ blocks and the model with $K = 1$, we write $\ell_m(K)$ for the value of Eq.~\eqref{eq:heldout} under the model with $K$ blocks, set $\delta_m(K) = \ell_m(K) - \ell_m(1)$, and compute the mean difference and its standard error,
\begin{align}
\Delta\ell(K) \;&=\; \frac{1}{|\mathcal{M}|} \sum_{m \in \mathcal{M}} \delta_m(K),
\label{eq:delta_ll} \\
\mathrm{SE}\{\Delta\ell(K)\} \;&=\; \biggl[\frac{1}{|\mathcal{M}|\,(|\mathcal{M}| - 1)} \sum_{m \in \mathcal{M}} \bigl\{\delta_m(K) - \Delta\ell(K)\bigr\}^2\biggr]^{1/2}.
\label{eq:se}
\end{align}
This standard error holds the fitted models and the controls fixed, and under regularity conditions, it is asymptotically valid for testing whether the two models predict equally well given the history, even though the events depend on each other \citep{giacomini2006}.

\subsubsection{Selecting the half-life and the number of blocks}
\label{sec:selection}

We first select the half-life $h$ with $K = 1$.
We fit the model with $K = 1$ for each value of $h$ in a grid of values chosen for each data set, including $h = \infty$, and select the value $h^{*}$ with the largest held-out log-likelihood $\bar{\ell}$ on the validation period.
Choosing $h$ with $K = 1$ fixes the statistics before blocks are considered and gives the model without blocks its best time scale.
We keep $h^{*}$ for all values of $K$.

We then select $K$ in two stages, with an upper bound $K_{\max} = \lceil \sqrt{|\mathcal{V}_t|}\, \rceil$, where $t$ is the start of the second unit of the validation period. 
In the first stage, we fit the model for every power of two, $K = 2^0, 2^1, 2^2, 2^3, \dots$, up to the largest one not exceeding $K_{\max}$.
Let $\hat{K}_1$ be the value of $K$ with the largest $\bar{\ell}$ in the first stage. 
In the second stage, we fit the model for every $K \neq \hat{K}_1$ with $\hat{K}_1/2 < K < 2\hat{K}_1$ and $K \le K_{\max}$. 
Let $\hat{K}_2$ be the value of $K$ with the largest $\bar{\ell}$ among all values fitted in the two stages.
We then fit the model for every value of $K$ from $2$ to $\hat{K}_2 - 1$ that has not been fitted, and the models for all values $K = 1, \dots, \hat{K}_2$ are thus available.
For each $K = 1, \dots, \hat{K}_2$, we compute the mean difference $D(K)$ between the held-out log-likelihoods of the models with $K$ and $\hat{K}_2$ blocks and its standard error $\mathrm{SE}\{D(K)\}$ by Eqs.~\eqref{eq:delta_ll} and \eqref{eq:se}, with $\ell_m(\hat{K}_2)$ in place of $\ell_m(1)$.
We select the smallest value $K^{*}$ with $D(K^{*}) \ge -\mathrm{SE}\{D(K^{*})\}$.
This is the one-standard-error rule \citep{hastie2009}, applied with the standard error of the paired difference because all values of $K$ are compared on the same events and controls.
We apply this procedure to each of the two algorithms of Section~\ref{sec:inference}, for which the model with $K = 1$ is the same, and obtain a value of $K^{*}$ for each.
We keep the algorithm whose model with its value of $K^{*}$ has the larger $\bar{\ell}$ on the validation period and call it the selected algorithm.
When both values of $K^{*}$ equal one, the selected model is the model with $K = 1$.
Hereafter, $K^{*}$ refers to the selected algorithm unless an algorithm is named.

\subsubsection{Assessing the selected model}
\label{sec:assessment}

With $h^{*}$, $K^{*}$, and the selected algorithm fixed, we merge the validation period into the training period and refit the model with $K^{*}$ blocks by the selected algorithm and the model with $K = 1$.
We then compute $\Delta\ell(K^{*})$ and its standard error by Eqs.~\eqref{eq:delta_ll} and \eqref{eq:se}, with the events of the test period in place of those of the validation period.
We test whether the blocks improve the predictions by the ratio of $\Delta\ell(K^{*})$ to its standard error, a one-sided comparison of the predictive log scores of the two models \citep{amisano2007}, and correct the $p$-values for the number of data sets with $K^{*} \ge 2$ by Holm's method \citep{holm1979}.
We regard the improvement as significant when the corrected $p$-value is below $0.005$ \citep{benjamin2018}.
If $K^{*} = 1$, no blocks are selected, and $\Delta\ell(K^{*}) = 0$ by definition.
For comparison, we also refit the model of the algorithm that was not selected, with its own value of $K^{*}$, and compute its $\Delta\ell(K^{*})$ on the test period in the same way.
In Table~\ref{tab:benchmark}, we correct the $p$-values of each algorithm for the number of data sets in which that algorithm selects $K^{*} \ge 2$.
We judge the significance of the improvement and carry out the analyses that follow with the selected algorithm.

\subsubsection{Comparing the history coefficients}
\label{sec:coefcompare}

When the improvement $\Delta\ell(K^{*})$ on the test period is significant, we compare the coefficients $\hat{\boldsymbol{\beta}}^{(1)}$ and $\hat{\boldsymbol{\beta}}^{(K^{*})}$ of the two refitted models.
We also report, for comparison, the coefficients of the model refitted by the algorithm that was not selected when its value of $K^{*}$ is at least two (Supplementary Section~S3).
We report the coefficients and their standard errors per standard deviation of each statistic.
The standard deviation is taken over the sampled risk sets of the events used for fitting, after the mean of the statistic in each sampled risk set is subtracted.
We multiply each coefficient and its standard error by this standard deviation after fitting.
This changes neither the fitted model nor the ratio of each coefficient to its standard error.
We compute the standard errors by the sandwich-type estimator $\mathbf{H}^{-1} \bigl(\sum_{m} \mathbf{s}_m \mathbf{s}_m^\top\bigr) \mathbf{H}^{-1}$, where $\mathbf{H}$ is the Hessian of Eq.~\eqref{eq:objective} at the maximizer and $\mathbf{s}_m$ is the gradient of the term of event $m$ in Eq.~\eqref{eq:sampled}.
These standard errors treat the block labels, $h^{*}$, and the controls as fixed, and they assume that the gradients of different events are uncorrelated.

We compare the coefficients to examine how the estimated history effects change when we add the block term to the RHEM.
A reduction in the absolute value of a coefficient is consistent with overlap between the patterns of co-occurrence captured by the history statistics and those captured by the estimated blocks.
We interpret these comparisons descriptively, as they cannot establish which mechanisms generated the observed events.

\section{Results}

\subsection{Synthetic data}
\label{sec:synthetic}

\begin{figure}[t]
\centering
\includegraphics[width=0.9\linewidth]{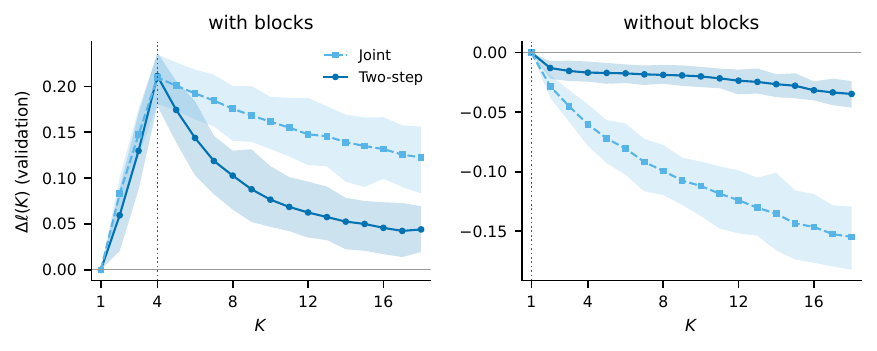}
\caption{Improvement $\Delta\ell(K)$ in held-out log-likelihood over the RHEM in the validation period, for synthetic data generated with $K = 4$ blocks (left) and without blocks (right), under two-step estimation (solid) and joint estimation (dashed).
Lines show the mean over 100 replicates, bands show the range between the 2.5th and 97.5th percentiles of the replicates, and the dotted line marks the true number of blocks.}
\label{fig:kcurves}
\end{figure}

\begin{table}[t]
\centering
\renewcommand{\arraystretch}{1.25}
\caption{Comparison with the RHEM in the test period and recovery of the block labels in the synthetic setting with $K = 4$ blocks.
Values are the mean $\pm$ standard deviation over 100 replicates.}
\vspace{1\baselineskip}
\label{tab:synthetic}
\begin{tabular}{@{}lccccc@{}}
\toprule
 & & & \multicolumn{3}{c}{$\Delta\ell(K^{*})$ by type of event} \\
\cmidrule(lr){4-6}
Algorithm & $\Delta\ell(K^{*})$ & ARI & New & Reactivated & Recent \\
\midrule
Joint & $0.208 \pm 0.021$ & $0.993 \pm 0.008$ & $0.157 \pm 0.024$ & $0.306 \pm 0.054$ & $0.248 \pm 0.045$ \\
Two-step & $0.209 \pm 0.021$ & $0.995 \pm 0.007$ & $0.158 \pm 0.023$ & $0.307 \pm 0.054$ & $0.248 \pm 0.045$ \\
\bottomrule
\end{tabular}
\end{table}

\begin{figure}[tp]
\centering
\includegraphics[width=\linewidth]{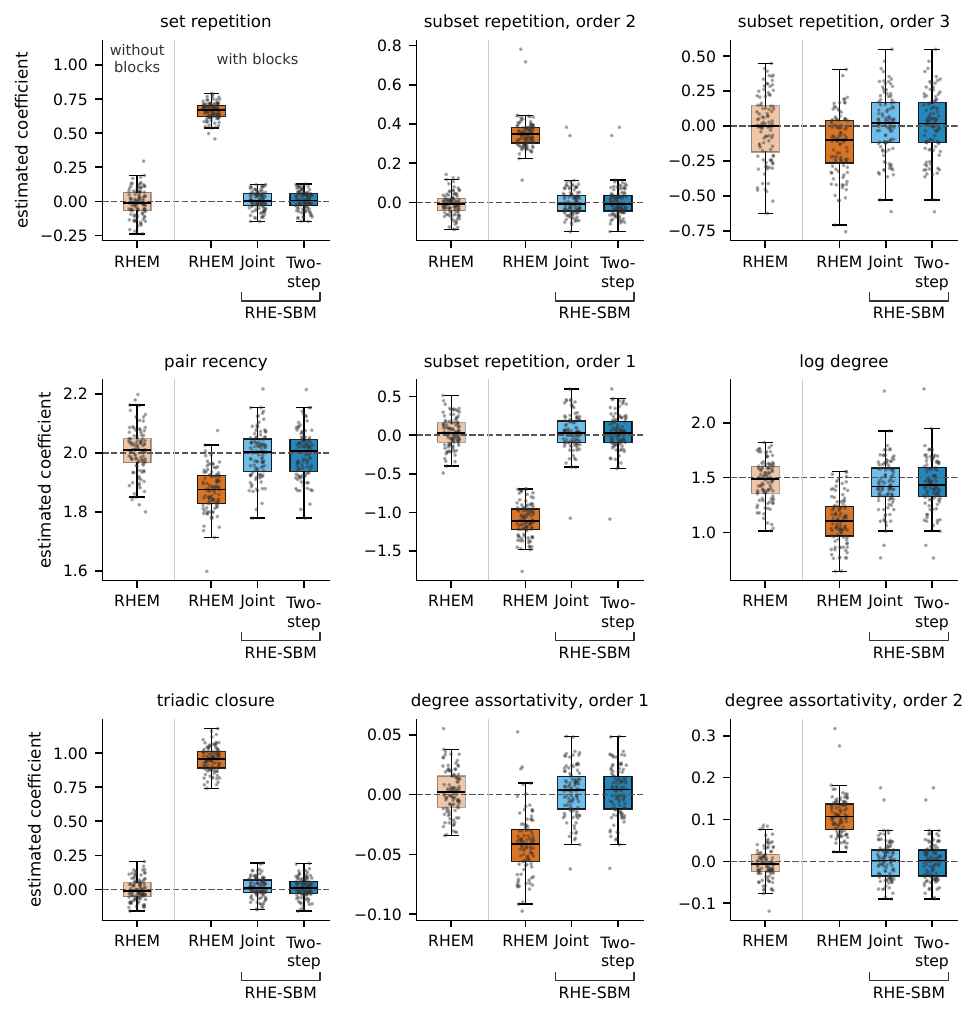}
\caption{Estimated coefficients of the history statistics at the selected half-life $h^{*}$ in synthetic data generated with the half-life $h = 1$ year (100 replicates for each setting).
Left of the gray line: the RHEM without blocks.
Right of the gray line: the RHEM and the RHE-SBM with $K^{*}$ blocks under joint and two-step estimation with blocks.
Dashed lines show the true values, boxes show the quartiles and the median, and whiskers extend to the most extreme values within 1.5 times the interquartile range.}
\label{fig:syncoef}
\end{figure}

We use synthetic data with ground-truth block labels, half-life, and coefficients to examine three aspects of the framework: whether it selects the true number of blocks and the true half-life; whether the selected RHE-SBM recovers the true block labels and predicts the hyperedges better than the RHEM; and how the RHEM and the RHE-SBM estimate the coefficients of the history statistics when the data have blocks.

To these ends, we generate data from the model in two settings, one with blocks and one without blocks.
In both settings, $N = 300$ nodes take part in $M = 10{,}000$ events.
In the setting with blocks, we divide the nodes at random into $K = 4$ blocks of 75 nodes, with $B_{kk} = 1.5$ and $B_{kk'} = -0.5$ for $k \neq k'$. 
In the setting without blocks, we set $K = 1$.
We place the events in their order on 2{,}000 days, five events per day, and draw the size of each event independently from $\{2, 3, 4, 5\}$ with probabilities $0.50$, $0.25$, $0.15$, and $0.10$.
Given these times and sizes, we draw the hyperedges in the order of the events from Eq.~\eqref{eq:choice} by rejection sampling.
We set the half-life $h = 1$ year and set the coefficients of the two history statistics, pair recency and log degree, to $2.0$ and $1.5$, respectively.
We use a unit of 200 days, which contains 1{,}000 events, and the burn-in period consists of the first two units.
We use the grid $h \in \{0.25, 0.5, 1, 2, 3, 5, 10, \infty\}$ years.
We generate 100 replicates in each setting and apply both algorithms to each replicate.

Figure~\ref{fig:kcurves} shows $\Delta\ell(K)$ in the validation period as a function of $K$ for each algorithm in both settings.
With blocks, the mean of $\Delta\ell(K)$ over the replicates rises to a maximum at the true value $K = 4$ and is smaller for every larger $K$, and without blocks, the mean is negative for every $K \ge 2$.
For both algorithms, the selected number of blocks equals the true value in every replicate: $K^{*} = 4$ in the setting with blocks and $K^{*} = 1$ in the setting without blocks.
The selected half-life $h^{*}$ equals the true value of 1 year in 97 of the 100 replicates with blocks and in all 100 replicates without blocks.
In the other three replicates, $h^{*}$ is one of the two adjacent values in the grid: 0.5 years in two replicates and 2 years in one.

We compare the RHE-SBM with RHEM in the setting with blocks.
The RHE-SBM with $K^{*} = 4$ blocks predicts the hyperedges of the test period better than the RHEM in every replicate.
We obtain $\Delta\ell(K^{*}) = 0.209 \pm 0.021$ (mean $\pm$ standard deviation over the replicates) under two-step estimation and $\Delta\ell(K^{*}) = 0.208 \pm 0.021$ under joint estimation, and $\Delta\ell(K^{*})$ exceeds seven times its standard error in every replicate (see Table~\ref{tab:synthetic}).

We measure the agreement between the estimated and the true block labels by the adjusted Rand index (ARI) \citep{hubert1985}, which equals 1 when two partitions of the nodes coincide up to the names of the blocks and has expected value 0 when the nodes are assigned to the blocks at random with the sizes of the blocks fixed.
The estimated block labels nearly coincide with the true ones: the ARI is $0.995 \pm 0.007$ under two-step estimation and $0.993 \pm 0.008$ under joint estimation (see Table~\ref{tab:synthetic}).

To examine which events the blocks help to predict, we classify each event $(t_m, e_m)$ of the test period by the history of the pairs of nodes in $e_m$.
We call the event \emph{new} if $e_m$ contains a pair of nodes that is contained in no event before $t_m$, \emph{recent} if every pair of nodes in $e_m$ is contained in an event at or after $t_m - h^{*}$ and before $t_m$, and \emph{reactivated} otherwise, where events with time stamp $t_m$ do not count as before $t_m$.
For each type, we compute $\Delta\ell(K^{*})$ and its standard error by Eqs.~\eqref{eq:delta_ll} and \eqref{eq:se} over the events of this type.
With blocks, new, reactivated, and recent events make up 56.8\%, 20.9\%, and 22.3\% of the events of the test period on average, and $\Delta\ell(K^{*})$ is positive for each type in every replicate under both algorithms (see Table~\ref{tab:synthetic}).

Figure~\ref{fig:syncoef} compares the coefficients of the history statistics, estimated at the selected half-life $h^{*}$, with their true values, which are 2.0 for pair recency, 1.5 for log degree, and 0 for the other statistics.
We report these coefficients per unit of each statistic as it enters $\mathbf{x}(e, t)$, the scale on which the true values are defined.
In the setting without blocks, the mean estimates of the RHEM are within $0.04$ of the true values. 
In the setting with blocks, the mean estimates of the RHEM deviate from the true values by up to $1.10$.
They are $+0.95$ for triadic closure, $+0.66$ for set repetition, $+0.35$ for subset repetition of order two, and $-1.10$ for subset repetition of order one, whose true values are 0, and $+1.11$ for log degree, whose true value is $1.5$.
With $K^{*} = 4$ blocks, these deviations largely disappear under both algorithms: the mean estimate is within $0.06$ of the true value for every statistic, and the largest remaining deviation, about $-0.06$, is for log degree.

\subsection{Empirical data}
\label{sec:empirical}

\begin{table}[t]
\centering
\renewcommand{\arraystretch}{1.25}
\caption{Data sets.}
\vspace{1\baselineskip}
\label{tab:data}
\begin{tabular}{@{}lrrrrrcc@{}}
\toprule
 & & \multicolumn{4}{c}{Number of events} & \multicolumn{2}{c}{Hyperedge size} \\
\cmidrule(lr){3-6} \cmidrule(lr){7-8}
Data set & Nodes & Burn-in & Training & Validation & Test & mean & max \\
\midrule
\multicolumn{8}{@{}l}{\emph{Face-to-face contact (unit: day)}} \\
contact-high-school & 327 & 25,369 & 43,355 & 70,814 & 32,497 & 2.1 & 5 \\
invs13 & 92 & 1,104 & 5,498 & 2,337 & 705 & 2.0 & 4 \\
invs15 & 217 & 11,161 & 45,036 & 12,063 & 5,562 & 2.0 & 4 \\
malawi-village & 86 & 5,857 & 73,110 & 14,055 & 6,920 & 2.0 & 4 \\
\addlinespace
\multicolumn{8}{@{}l}{\emph{E-mail (unit: month)}} \\
email-eu & 986 & 105,949 & 54,814 & 32,115 & 15,049 & 2.6 & 40 \\
\addlinespace
\multicolumn{8}{@{}l}{\emph{Tags of questions on Q\&A sites (unit: year)}} \\
tags-math-sx & 1,627 & 97,565 & 92,589 & 232,916 & 135,202 & 2.8 & 5 \\
tags-ask-ubuntu & 3,021 & 73,303 & 34,274 & 67,312 & 44,187 & 3.1 & 5 \\
\addlinespace
\multicolumn{8}{@{}l}{\emph{Papers in network science (unit: year)}} \\
ns-authors & 331 & 63,249 & 15,111 & 14,153 & 6,586 & 3.6 & 52 \\
ns-papers & 1,361 & 87,523 & 19,741 & 17,819 & 8,109 & 5.7 & 164 \\
ns-institutions & 268 & 15,312 & 3,492 & 3,291 & 1,570 & 2.3 & 28 \\
\bottomrule
\end{tabular}
\end{table}

We use ten empirical data sets (Table~\ref{tab:data}), seven of which are temporal hypergraphs from XGI-DATA \citep{landry2023}.
Four of these record face-to-face contacts between people wearing proximity sensors: contact-high-school in a high school \citep{mastrandrea2015, benson2018}, invs13 and invs15 in an office building in two campaigns \citep{genois2015, genois2018}, and malawi-village in a village in rural Malawi \citep{ozella2021}.
In these contact data sets, an event is a set of people recorded in contact with each other at the same time; the unit of time is a day, and the grid of the half-life consists of 1, 3, 10, and 30 minutes, 1 and 3 hours, 1 day, and $\infty$.
One, email-eu, records e-mails within a European research institution \citep{leskovec2007, paranjape2017, yin2017, benson2018}, and an event is the sender and the recipients of an e-mail; the unit is a month, and the grid consists of 1 and 3 hours, 1 and 3 days, 1 week, 1 and 3 months, and $\infty$.
Two, tags-math-sx and tags-ask-ubuntu, record the tags of the questions on two question-and-answer sites of Stack Exchange \citep{benson2018}, and an event is the set of tags of a question; the unit is a year counted back from the last event, and the grid consists of 1 day, 1 week, 1 and 3 months, 1 year, and $\infty$.

We construct the other three data sets (ns-authors, ns-papers, and ns-institutions) from a set of network science papers in the OpenAlex snapshot dated March 30, 2026 \citep{priem2022}.
Their nodes are the 2\% of the authors, papers, and institutions, respectively, that received the highest number of citations from the papers in this set published before 2020.
In each of these data sets, an event is a single paper $w$ in this set, and its hyperedge is the set of nodes that are authors of the papers that $w$ cites (ns-authors), papers that $w$ cites (ns-papers), or institutions of the authors listed in $w$ (ns-institutions).
In ns-authors, a cited paper contributes to the hyperedge only if exactly one of its authors is a node.
The unit is a year, and the grid consists of 1, 2, 3, 5, and 10 years and $\infty$.

In all ten data sets, a node becomes available at the time of the first event that contains it, except that an author in ns-authors becomes available at the publication of the author's first paper in the set of network science papers and a paper in ns-papers becomes available at its publication.
The time at which a node becomes available is thus taken from the events themselves, and the predictions of later events are conditional on it.
We describe further details in Supplementary Section~S1, including the construction of the data sets, the resolution of the time stamps, and the periods of each data set.

\begin{table}[t]
\centering
\renewcommand{\arraystretch}{1.25}
\caption{Selected half-life $h^{*}$, selected number of blocks $K^{*}$, and difference $\Delta\ell(K^{*})$ in held-out log-likelihood over the RHEM in the test period ($\pm$ standard error) for each algorithm.
Stars mark one-sided $p$-values corrected for multiple comparisons within each column by Holm's method \citep{holm1979}: $^{***}p < 0.005$, $^{**}p < 0.01$, $^{*}p < 0.05$.
We regard an improvement as significant when $p < 0.005$.
For each data set, bold marks the algorithm selected by its held-out log-likelihood in the validation period, without using the test period.}
\vspace{1\baselineskip}
\label{tab:benchmark}
\begin{tabular}{@{}lccccc@{}}
\toprule
 & & \multicolumn{2}{c}{Joint} & \multicolumn{2}{c}{Two-step} \\
\cmidrule(lr){3-4}\cmidrule(lr){5-6}
Data set & $h^{*}$ & $K^{*}$ & $\Delta\ell(K^{*})$ & $K^{*}$ & $\Delta\ell(K^{*})$ \\
\midrule
contact-high-school & 10 minutes & 1 & $0$ & 8 & $\boldsymbol{0.0038 \pm 0.0007}^{***}$ \\
invs13 & 10 minutes & 1 & $0$ & 1 & $0$ \\
invs15 & 10 minutes & 5 & $0.0039 \pm 0.0016^{*}$ & 10 & $\boldsymbol{0.0019 \pm 0.0018}$ \\
malawi-village & 10 minutes & 3 & $\boldsymbol{0.0022 \pm 0.0010}^{*}$ & 7 & $0.0007 \pm 0.0011$ \\
email-eu & 3 months & 3 & $\boldsymbol{0.0195 \pm 0.0022}^{***}$ & 29 & $0.0148 \pm 0.0019^{***}$ \\
tags-math-sx & 1 year & 2 & $0.0042 \pm 0.0004^{***}$ & 23 & $\boldsymbol{0.0078 \pm 0.0004}^{***}$ \\
tags-ask-ubuntu & 3 months & 1 & $0$ & 44 & $\boldsymbol{0.0171 \pm 0.0013}^{***}$ \\
ns-authors & 3 years & 4 & $\boldsymbol{0.0181 \pm 0.0036}^{***}$ & 5 & $0.0116 \pm 0.0021^{***}$ \\
ns-papers & 3 years & 2 & $0.0283 \pm 0.0047^{***}$ & 20 & $\boldsymbol{0.0183 \pm 0.0028}^{***}$ \\
ns-institutions & 2 years & 1 & $0$ & 6 & $\boldsymbol{0.0317 \pm 0.0068}^{***}$ \\
\bottomrule
\end{tabular}
\end{table}

The RHE-SBM with the selected algorithm predicts the hyperedges of the test period significantly better than the RHEM in seven of the ten data sets (see Table~\ref{tab:benchmark}): contact-high-school, email-eu, tags-math-sx, tags-ask-ubuntu, ns-authors, ns-papers, and ns-institutions.
Of the other three data sets, neither algorithm selects blocks in invs13, and the RHE-SBM does not predict significantly better than the RHEM in invs15 and malawi-village.

The selected algorithm differs between the data sets, and the algorithm selected on the validation period also yields the larger improvement on the test period in seven of the nine data sets in which at least one algorithm selects $K^{*} \ge 2$; the exceptions are invs15 and ns-papers.
The two algorithms can select very different numbers of blocks, for example $K^{*} = 44$ under two-step estimation and $K^{*} = 1$ under joint estimation in tags-ask-ubuntu.
The two algorithms estimate the block labels in different ways: two-step estimation takes them from the co-occurrences of the nodes before the history effects are fitted, whereas joint estimation chooses them together with the history effects.
In the synthetic data, which are generated from the model, both algorithms recover block labels that nearly coincide with the true ones, and both select the true number of blocks.
In the empirical data, the two algorithms may estimate different block labels, and the number of blocks that predicts best then depends on the algorithm.
We therefore focus on the improvement and the history effects of the selected model rather than on its number of blocks.

\begin{table}[t]
\centering
\renewcommand{\arraystretch}{1.25}
\caption{Difference $\Delta\ell(K^{*})$ in the test period by type of event ($\pm$ standard error) under the selected model.
Shares are those of the events in the test period.}
\vspace{1\baselineskip}
\label{tab:eventtypes}
\small
\begin{tabular}{@{}lcccccc@{}}
\toprule
 & \multicolumn{3}{c}{Share of events} & \multicolumn{3}{c}{$\Delta\ell(K^{*})$} \\
\cmidrule(lr){2-4}\cmidrule(lr){5-7}
Data set & New & Reactivated & Recent & New & Reactivated & Recent \\
\midrule
contact-high-school & 1.5\% & 11.0\% & 87.4\% & $+0.0418 \pm 0.0273$ & $+0.0342 \pm 0.0046$ & $-0.0007 \pm 0.0003$ \\
email-eu & 3.1\% & 2.3\% & 94.6\% & $+0.3779 \pm 0.0337$ & $+0.3006 \pm 0.0366$ & $+0.0008 \pm 0.0018$ \\
tags-math-sx & 9.4\% & 5.1\% & 85.5\% & $+0.0589 \pm 0.0031$ & $+0.0337 \pm 0.0031$ & $+0.0007 \pm 0.0003$ \\
tags-ask-ubuntu & 23.9\% & 27.7\% & 48.4\% & $+0.0508 \pm 0.0040$ & $+0.0171 \pm 0.0028$ & $+0.0006 \pm 0.0009$ \\
ns-authors & 4.2\% & 8.7\% & 87.2\% & $+0.0718 \pm 0.0219$ & $+0.0545 \pm 0.0143$ & $+0.0120 \pm 0.0038$ \\
ns-papers & 17.3\% & 19.9\% & 62.8\% & $+0.0454 \pm 0.0071$ & $+0.0475 \pm 0.0071$ & $+0.0016 \pm 0.0032$ \\
ns-institutions & 18.6\% & 24.6\% & 56.8\% & $+0.0437 \pm 0.0181$ & $+0.0622 \pm 0.0159$ & $+0.0145 \pm 0.0078$ \\
\bottomrule
\end{tabular}
\end{table}

In all seven data sets with a significant improvement, recent events are the most common type and have the smallest improvement per event (see Table~\ref{tab:eventtypes}).
They thus lower the total improvement $\Delta\ell(K^{*})$, which is the average of the improvements for the three types weighted by their shares.
For new and reactivated events, the improvement exceeds twice its standard error in all seven data sets, except for new events in contact-high-school (1.5\% of the events).
The blocks thus help most in predicting events with a pair of nodes that has not co-occurred recently.

\begin{table}[t]
\centering
\renewcommand{\arraystretch}{1.25}
\caption{Coefficients of the history statistics in contact-high-school for the RHEM and for the RHE-SBM fitted by two-step estimation ($K^{*} = 8$).
Joint estimation selects $K^{*} = 1$, for which the RHE-SBM reduces to the RHEM.
We report the coefficients and their standard errors (in parentheses) per standard deviation of each statistic.
In the last column, the block labels are fixed at the nine classes of the students.}
\vspace{1\baselineskip}
\label{tab:coefficients}
\begin{tabular}{@{}lccc@{}}
\toprule
 & & \multicolumn{2}{c}{RHE-SBM} \\
\cmidrule(lr){3-4}
Statistic & RHEM & Estimated ($K^{*} = 8$) & Classes ($K = 9$) \\
\midrule
\multicolumn{4}{@{}l}{\emph{Repetition}} \\
Set repetition & $+0.062$ ($0.013$) & $+0.018$ ($0.012$) & $+0.018$ ($0.012$) \\
Subset repetition, order 2 & $+0.509$ ($0.011$) & $+0.503$ ($0.011$) & $+0.492$ ($0.011$) \\
Subset repetition, order 3 & $+0.164$ ($0.036$) & $+0.134$ ($0.033$) & $+0.132$ ($0.032$) \\
Pair recency & $+0.989$ ($0.012$) & $+0.959$ ($0.012$) & $+0.960$ ($0.012$) \\
\addlinespace
\multicolumn{4}{@{}l}{\emph{Activity}} \\
Subset repetition, order 1 & $-0.701$ ($0.015$) & $-0.467$ ($0.017$) & $-0.421$ ($0.017$) \\
Log degree & $+0.622$ ($0.014$) & $+0.646$ ($0.014$) & $+0.645$ ($0.014$) \\
\addlinespace
\multicolumn{4}{@{}l}{\emph{Structure}} \\
Triadic closure & $+1.210$ ($0.013$) & $+0.590$ ($0.018$) & $+0.501$ ($0.020$) \\
Degree assortativity, order 1 & $-0.138$ ($0.013$) & $-0.075$ ($0.013$) & $-0.059$ ($0.013$) \\
Degree assortativity, order 2 & $-0.029$ ($0.010$) & $-0.040$ ($0.011$) & $-0.046$ ($0.011$) \\
\bottomrule
\end{tabular}
\end{table}

In the contact-high-school data, the class of each student is recorded independently of the events \citep{mastrandrea2015}.
The nine classes, which have 29 to 44 students each, provide an external reference for the estimated blocks \citep{chodrow2021, nakajima2025attributed, nakajima2025multiorder}.
Most contacts occur within classes.
The selected model, fitted by two-step estimation with $h^{*} = 10$ minutes, has $K^{*} = 8$ blocks, and the ARI between these blocks and the classes is $0.85$.
For eight of the nine classes, a large majority of the students of the class are in one block, a different one for each class (see also Supplementary Section~S2).
The 33 students of the remaining class, MP, are divided between the blocks of MP*1 (25 students) and MP*2 (8 students).
These three classes have the same specialization, mathematics and physics \citep{mastrandrea2015}, and more contacts with each other than with the other six classes.
The blocks, estimated from the events alone, thus largely recover the classes.

Table~\ref{tab:coefficients} shows the coefficients of the history statistics per standard deviation of each statistic for the RHEM, the RHE-SBM with the estimated blocks, and the RHE-SBM with the classes as blocks.
With the estimated blocks, the coefficient of triadic closure falls from $+1.21$ to $+0.59$, and with the classes as blocks, it falls to $+0.50$.
With the other terms of $u(e, t)$ held fixed, an increase of one standard deviation in triadic closure thus multiplies the relative rate $\exp\{u(e, t)\}$ of a hyperedge by about $3.4$ under the RHEM but by about $1.8$ with the estimated blocks.
The coefficients of subset repetition of order one and degree assortativity of order one also move toward zero, from $-0.70$ to $-0.47$ and from $-0.14$ to $-0.08$.
In contrast, the coefficients of the repetition statistics, including pair recency, change by less than $0.05$, and the blocks thus do not shrink all coefficients alike.
In each of the other six data sets with a significant improvement, the absolute value of the coefficient of triadic closure is also smaller under the selected model than under the RHEM, and in five of them another coefficient, most often that of an activity statistic, changes more (see Supplementary Section~S3).
What the RHEM estimates as the effect of triadic closure thus partly reflects the block structure.

\section{Discussion}

We have developed the RHE-SBM, which adds latent blocks of nodes to the RHEM and shares the coefficients of the history statistics across all pairs of blocks.
Comparing the two models in synthetic and empirical data, we find that what the RHEM estimates as history effects, in particular the effect of triadic closure, partly reflects block structure estimated from the events.
In the empirical data, most coefficients of the history statistics keep their signs and change mainly in magnitude.
We suggest comparing the coefficients of the RHEM with those of the RHE-SBM fitted to the same events before interpreting an estimated history effect, part of which may reflect block structure.

Adding a random effect for each node, which represents an unobserved tendency of the node to form ties, can make estimates of transitivity and triadic closure smaller, or indistinguishable from zero, in exponential random graph models \citep{thiemichen2016}, stochastic actor-oriented models \citep{ceoldo2024}, and directed dyadic relational event models \citep{juozaitiene2024}.
We find the same for block structure in relational hyperevent models.
In our synthetic data generated with blocks but without triadic closure, the RHEM assigns an effect to triadic closure, whereas the RHE-SBM gives an estimate close to zero.
In each empirical data set in which block structure improves the predictions significantly, the coefficient of triadic closure under the selected model moves toward zero, by amounts that differ between the data sets.
While the RHEM already represents differences in activity between nodes by the activity statistics, in the RHE-SBM, unlike a random effect of a node, block structure represents which nodes tend to take part in events together.
Part of an estimated effect of triadic closure can thus reflect not only differences in activity between nodes but also which nodes tend to co-occur.

In a previous study on e-mails among the members of a university, the probability of a new tie increased with the number of mutual acquaintances both for pairs with and without shared classes \citep{kossinets2006}.
Similarly, in the contact-high-school data used in our study, the coefficient of triadic closure remains positive with the classes of students as blocks, although it moves toward zero.
The events of contact-high-school may not distinguish closure through third nodes from co-presence that the classes do not record.
In the other data sets as well, the change in the coefficients indicates only an association between block structure and the history statistics, and in a static network, dense regions produced by closure can themselves appear as block structure \citep{peixoto2022}.
In e-mails within a company, any predictive power of triadic effects has been argued to come only from their correlation with exogenous factors \citep{perry2013}.
A field experiment on social media, motivated by the observation that mutual connections co-occur with other factors that contribute to tie formation, found a tendency toward triadic closure that was substantial but smaller than the observational estimates from the university \citep{mosleh2025}.
Consistent with these studies, the coefficient of triadic closure moves toward zero with the block structure of the selected model, which represents one such factor, and remains positive with the recorded classes in our analyses.

Combining latent blocks or communities with dependence on earlier interactions can improve the prediction of later interactions for dyadic relational events \citep{dubois2013, arastuie2020} and synthetic dynamic networks \citep{safdari2022}.
In line with these studies, adding block structure to the history statistics improves the prediction of later relational hyperevents significantly in most of the empirical data sets.
In these data sets, broken down by type of event, the improvement per event is much larger for new and reactivated events than for recent events, the most common type.
This result is partially consistent with the observation for dynamic link prediction that memorizing past edges is not helpful for predicting edges that have not been observed before \citep{poursafaei2022}, although triadic closure and the activity statistics of the RHEM, unlike memorization, can take nonzero values for a hyperedge in which no two nodes have co-occurred before.
A small improvement averaged over all events can hide a much larger improvement for new and reactivated events, and evaluating models of relational hyperevents by type of event can show what latent structure adds to the history statistics.

Stochastic blockmodels for dyadic relational events and temporal hypergraphs have been fitted either by joint estimation \citep{dubois2013} or by two-step estimation \citep{arastuie2020, zhu2025}.
We select the algorithm by the prediction of later events, as proposed for comparing specifications of dyadic relational event models \citep{brandenberger2019}.
In our empirical data, neither algorithm predicts later events better in every data set, and the two may estimate different block structures, although both accurately recover the true blocks in the synthetic data.
Two-step estimation is computationally much lighter than joint estimation because it fits the model once for the block labels given by spectral clustering.
It also improves the predictions significantly in every data set in which joint estimation does and in some others as well (see Table~\ref{tab:benchmark}).
Using two-step estimation alone, however, would reverse the change in the coefficient of triadic closure in the email-eu and ns-authors data sets, where joint estimation is selected (see Supplementary Section~S3).
The conclusions thus rest on the criterion used to select the algorithm and the number of blocks.
Besides the prediction of later events, information criteria \citep{lakdawala2026, zhu2025} and Bayesian approaches \citep{riolo2017, peixoto2022} have been used to select the number of latent classes or blocks.
We did not compare these criteria with the prediction of later events and leave further comparison to future work.

The RHE-SBM assumes that each node belongs to one block throughout, that the block term of a hyperedge averages over its pairs of nodes with the same affinities for all hyperedge sizes, and that the coefficients of the history statistics are shared by all pairs of blocks.
In social networks, however, groups can emerge from the formation of positive and negative ties, through mechanisms such as transitivity among friends, and individuals often belong to several, partly overlapping groups \citep{stadtfeld2020}.
In stochastic blockmodels for hypergraphs, nodes can belong to several communities through mixed memberships \citep{contisciani2022, ruggeri2023}, memberships can change between snapshots of a hypergraph \citep{zhu2025}, the probability of a hyperedge can depend jointly on the memberships of all its nodes rather than on its pairs of nodes \citep{contisciani2022, salespardo2023}, and the affinities between communities can differ between hyperedge sizes \citep{salespardo2023, nakajima2025multiorder}.
Such block structure could be modeled together with the history statistics of an RHEM, with history effects that differ between blocks or other contexts \citep{dubois2013, lerner2026} and with memberships predicted by covariates \citep{lakdawala2026}.
These models would allow one to ask not only how much of an estimated history effect reflects group structure but also how groups and history effects shape each other over time, which warrants future work.

\section*{Acknowledgments}

K.N.~acknowledges financial support partly from the JST ACT-X Grant Number JPMJAX24CI, partly from the JST ASPIRE Grant Number JPMJAP2328, and partly from the JSPS KAKENHI Grant Number JP25H01122.
While preparing this manuscript, the author used Claude Opus 5.5 (Anthropic) for language editing, code development, and data analysis.

\section*{Data and Code availability}
The seven data sets from XGI-DATA \citep{landry2023} are publicly available under the names \texttt{contact-\allowbreak high-\allowbreak school}, \texttt{invs13}, \texttt{invs15}, \texttt{malawi-\allowbreak village}, \texttt{email-\allowbreak eu}, \texttt{tags-\allowbreak math-\allowbreak sx}, and \texttt{tags-\allowbreak ask-\allowbreak ubuntu}.
The classes of the students in contact-high-school are available at \url{https://www.sociopatterns.org/datasets/high-school-contact-and-friendship-networks/} \citep{mastrandrea2015}.
The three network science data sets, which we built from OpenAlex \citep{priem2022}, the set of papers from which we built them, the synthetic data sets, the results of all analyses in this paper, and the code that produces the results are available on Zenodo: \url{https://doi.org/10.5281/zenodo.25497581}.

\newpage

\begin{center}
\vspace*{12pt}
{\Large Supplementary Information for:\\
\vspace{12pt}
Relational Hyperevent Stochastic Blockmodels for Temporal Hypergraphs}
\vspace{12pt} \\
\end{center}

\begin{center}
Kazuki Nakajima
\vspace{24pt}
\end{center}
\suppressfloats[t]

\setcounter{figure}{0}
\setcounter{table}{0}
\setcounter{section}{0}
\setcounter{equation}{0}
\renewcommand{\thesection}{S\arabic{section}}
\renewcommand{\thefigure}{S\arabic{figure}}
\renewcommand{\thetable}{S\arabic{table}}
\renewcommand{\theequation}{S\arabic{equation}}
\renewcommand{\theHsection}{S\arabic{section}}
\renewcommand{\theHfigure}{S\arabic{figure}}
\renewcommand{\theHtable}{S\arabic{table}}
\renewcommand{\theHequation}{S\arabic{equation}}

\section{Empirical data sets}
\label{si:data}

This section gives the rules by which we construct the ten empirical data sets and divide their events into periods, and Table~\ref{tab:data} of the main text gives their sizes.
We call contact-high-school, invs13, invs15, and malawi-village the contact data.

\subsection{Common definitions}
\label{si:common}

An event is a time stamp together with a set of at least two distinct nodes, and we keep every event as a separate event, even if another event has the same hyperedge.
Events that share a time stamp do not enter each other's history.
A node becomes available at the time stamp of the first event that contains it, except in ns-authors and ns-papers (Section~\ref{sec:empirical} of the main text), and we do not use an event that contains a node before the node becomes available.

We divide the events that we use into the four periods of the main text.
We count only the units that contain at least one event, and an event whose time stamp falls on the boundary between two units belongs to the later unit.
Table~\ref{tab:si_periods} gives the periods of each data set.
In the grids of the half-life and in the units of tags-math-sx and tags-ask-ubuntu, a year is 365.25 days and a month is one twelfth of a year.
For every model fitted in the selection of $h$ and $K$ and in the assessment on the test period, the last event used for fitting precedes the first event evaluated.

\begin{table}[t]
\centering
\renewcommand{\arraystretch}{1.15}
\caption{
Periods of the data sets.
For the contact data and email-eu, the dates are those of the time stamps in XGI-DATA.
For tags-math-sx and tags-ask-ubuntu, $T$ is the time stamp of the last event, 7.10 years after the first event in tags-math-sx and 8.63 years after it in tags-ask-ubuntu, and the periods are given in years of 365.25 days before $T$.
}
\vspace{1\baselineskip}
\label{tab:si_periods}
\small
\begin{tabular}{@{}>{\raggedright\arraybackslash}p{3.5cm}>{\raggedright\arraybackslash}p{3.0cm}>{\raggedright\arraybackslash}p{3.0cm}>{\raggedright\arraybackslash}p{3.4cm}>{\raggedright\arraybackslash}p{2.0cm}@{}}
\toprule
Data set & Burn-in & Training & Validation (two units) & Test \\
\midrule
contact-high-school & Dec~2, 2013 & Dec~3, 2013 & Dec~4 and~5, 2013 & Dec~6, 2013 \\
\addlinespace
invs13 and invs15 & Jun~24, 2013 & Jun~25 to Jul~2, 2013 & Jul~3 and~4, 2013 & Jul~5, 2013 \\
\addlinespace
malawi-village & Dec~22, 2019 & Dec~23, 2019, to Jan~1,~2020 & Jan~2 and~3, 2020 & Jan~4, 2020 \\
\addlinespace
email-eu & Sep~20, 2003, to Jun~2004 & Jul to Nov~2004 & Dec~2004 and Jan~2005 & Feb~2005 \\
\addlinespace
tags-math-sx and tags-ask-ubuntu & before $T - 4$ & $T - 4$~to~$T - 3$ & $T - 3$~to~$T - 2$ and $T - 2$~to~$T - 1$ & $T - 1$~to~$T$ \\
\addlinespace
ns-authors, ns-papers, and ns-institutions & 2000 to 2019 & 2020 and 2021 & 2022 and 2023 & 2024 \\
\bottomrule
\end{tabular}
\end{table}

\subsection{Data sets from XGI-DATA}
\label{si:xgi}

We obtained the seven data sets from XGI-DATA \citep{landry2023_sm}: contact-high-school, invs13, invs15, malawi-village, email-eu, tags-math-sx, and tags-ask-ubuntu.
Each hyperedge with a time stamp and at least two distinct nodes becomes an event, and the nodes of a data set are the nodes that appear in at least one event.
We use the time stamps as recorded.

The contact data record time stamps at a resolution of 20 seconds.
The unit of time for the periods is a calendar day of the time stamps as given in XGI-DATA.
invs13 and invs15 record two working weeks, and the two weekend days between the weeks have no events and do not count as units.

The email-eu data record time stamps to the second.
In these data, each hyperedge consists of a sender and all the recipients that the sender e-mailed at the same second \citep{benson2018_sm}, and the sender is not distinguished from the recipients.
The unit of time is a calendar month of the time stamps in UTC.
After the test period of February 2005 and a gap of about nine months, 1,581 further events occur from November 25 to December 1, 2005, and we do not use them.

The tags-math-sx and tags-ask-ubuntu data record time stamps to the millisecond as the time elapsed since the first record of each data set.
These data sets have no calendar, and the unit of time is a year counted back from the last event (see Table~\ref{tab:si_periods}).

\subsection{Network science data sets}
\label{si:ns}

\subsubsection{Papers}

From the OpenAlex snapshot dated March 30, 2026 \citep{priem2022_sm}, we use the papers (i.e., articles and reviews) that were published from 1900 to 2025, that OpenAlex marks as not retracted, and that have a title and at least one OpenAlex author ID.
The set of network science papers consists of the 64,338 of these papers whose primary topic in OpenAlex is ``Complex Network Analysis Techniques'' and the 162,801 others that cite at least two of these 64,338: 227,139 papers in total.
We define this set from the whole snapshot, and some papers belong to it only because they cite a paper of this primary topic with a later publication date in OpenAlex.
We use the publication date, the authors with an OpenAlex author ID and their affiliations, and the references of each paper as recorded in the snapshot.
We use the 2,612,016 citations from a paper of the set to another paper of the set.

\subsubsection{Nodes}

In each data set, the nodes are the 2\% of the authors, papers, or institutions considered below that received the most citations from papers of the set published before 2020, where we do not count a citation between two papers that share an author.
\begin{itemize}
\item ns-authors: we consider the 16,527 authors with at least five papers published before 2020.
An author receives one citation whenever a paper published before 2020 cites one of the author's papers published before 2020.
This gives 331 nodes.
\item ns-papers: we consider the 68,027 papers published before 2020 that are cited at least once by papers published before 2020 that share no author with them.
This gives 1,361 nodes.
\item ns-institutions: we call the first institution in the list of affiliations that OpenAlex records for an author in a paper the first affiliation of the author in the paper, and we consider the 13,395 institutions that are the first affiliation of an author in a paper of the set published before 2020.
When OpenAlex lists the same author more than once in a paper, we take the first affiliation of each listing.
An institution receives one citation whenever a paper of the set published before 2020 cites another such paper in which the institution is the first affiliation of an author.
This gives 268 nodes.
\end{itemize}
We use the OpenAlex author IDs.
Given this set, the nodes are determined only from the citations among its papers published before 2020, the start of the training period.

\subsubsection{Events and hyperedges}

In each data set, an event is a paper $w$ of the set published from 2000 to 2024, its time stamp is the publication date of $w$ in OpenAlex, and its hyperedge is a set of nodes.
We keep the events whose hyperedges have at least two nodes and set no upper limit on their size.
\begin{itemize}
\item ns-authors: the hyperedge is the set of node authors who are the only node author of a paper of the set that $w$ cites, except the authors of $w$.
Of the 331 node authors, 20 appear in no event, but they remain available and belong to candidate hyperedges in the risk sets.
\item ns-papers: the hyperedge is the set of node papers that $w$ cites, except those that share an author with $w$.
\item ns-institutions: the hyperedge is the set of node institutions that are the first affiliation of an author of $w$.
\end{itemize}
Every node becomes available before 2020.
Some papers cite a paper whose publication date in OpenAlex is later than their own, and we do not use the 39 events of ns-authors and the 3,868 events of ns-papers that contain a node before the node becomes available.
In ns-authors, an author who is already available can also belong to the hyperedge of $w$ through such a later paper alone.

\section{Estimated blocks and classes in contact-high-school}
\label{si:classes}

\begin{figure}[t]
\centering
\includegraphics[width=0.45\linewidth]{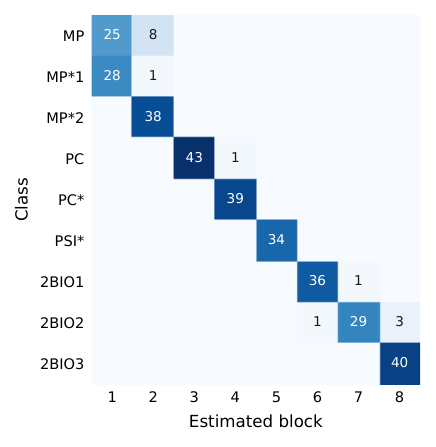}
\caption{Numbers of students in each class (rows) and each block (columns) estimated in contact-high-school by two-step estimation with $K^{*} = 8$ blocks and $h^{*} = 10$ minutes.
Blocks are numbered in the order of the classes to which most of their students belong, and empty cells are zero.}
\label{fig:classes_blocks}
\end{figure}

Figure~\ref{fig:classes_blocks} compares the blocks estimated in contact-high-school with the classes of the students \citep{mastrandrea2015_sm}.
The blocks are those of the selected model, fitted by two-step estimation to the events before the test period.

We take the class of each student from the list of contacts in the SocioPatterns data set \citep{mastrandrea2015_sm}, which records the classes of the two students in each contact, and assign it to the node of contact-high-school that takes part in the events with the same time stamps and sizes as the student.
With this assignment, the events built from the SocioPatterns list of contacts coincide with those of contact-high-school.

\section{Coefficients of the history statistics}
\label{si:coefficients}

Tables~\ref{tab:coefficients_xgi_email_eu}--\ref{tab:coefficients_nsi2} show, as in Table~\ref{tab:coefficients} of the main text, the coefficients of the history statistics for the RHEM and for the RHE-SBM fitted by each algorithm that selects $K^{*} \geq 2$, in the six data sets other than contact-high-school in which the improvement $\Delta\ell(K^{*})$ on the test period with the selected algorithm is significant.
In email-eu, $\hat{K}_2$ of two-step estimation equals the upper bound $K_{\max} = 32$, and the one-standard-error rule selects $K^{*} = 29$.

\begin{table}[H]
\centering
\small
\renewcommand{\arraystretch}{1.25}
\caption{Coefficients of the history statistics in email-eu for the RHEM and for the RHE-SBM fitted by joint estimation ($K^{*} = 3$) and by two-step estimation ($K^{*} = 29$).
Joint estimation is selected by the held-out log-likelihood in the validation period.
We report the coefficients and their standard errors (in parentheses) per standard deviation of each statistic.}
\vspace{1\baselineskip}
\label{tab:coefficients_xgi_email_eu}
\begin{tabular}{@{}lccc@{}}
\toprule
 & & \multicolumn{2}{c}{RHE-SBM} \\
\cmidrule(lr){3-4}
Statistic & RHEM & Joint ($K^{*} = 3$) & Two-step ($K^{*} = 29$) \\
\midrule
\multicolumn{4}{@{}l}{\emph{Repetition}} \\
Set repetition & $+3.132$ ($0.423$) & $+2.453$ ($0.338$) & $+2.367$ ($0.368$) \\
Subset repetition, order 2 & $+0.320$ ($0.041$) & $+0.579$ ($0.039$) & $+0.356$ ($0.040$) \\
Subset repetition, order 3 & $+0.393$ ($0.042$) & $+0.433$ ($0.037$) & $+0.378$ ($0.042$) \\
Pair recency & $+1.384$ ($0.012$) & $+1.183$ ($0.012$) & $+1.259$ ($0.013$) \\
\addlinespace
\multicolumn{4}{@{}l}{\emph{Activity}} \\
Subset repetition, order 1 & $-0.513$ ($0.046$) & $+0.163$ ($0.050$) & $-0.388$ ($0.050$) \\
Log degree & $+1.207$ ($0.046$) & $+0.344$ ($0.048$) & $+1.499$ ($0.050$) \\
\addlinespace
\multicolumn{4}{@{}l}{\emph{Structure}} \\
Triadic closure & $-0.366$ ($0.039$) & $+0.027$ ($0.035$) & $-0.557$ ($0.039$) \\
Degree assortativity, order 1 & $-0.112$ ($0.016$) & $-0.051$ ($0.018$) & $-0.103$ ($0.017$) \\
Degree assortativity, order 2 & $-0.341$ ($0.027$) & $-0.201$ ($0.028$) & $-0.312$ ($0.026$) \\
\bottomrule
\end{tabular}
\end{table}

\begin{table}[H]
\centering
\small
\renewcommand{\arraystretch}{1.25}
\caption{Coefficients of the history statistics in tags-math-sx for the RHEM and for the RHE-SBM fitted by joint estimation ($K^{*} = 2$) and by two-step estimation ($K^{*} = 23$).
Two-step estimation is selected by the held-out log-likelihood in the validation period.
We report the coefficients and their standard errors (in parentheses) per standard deviation of each statistic.}
\vspace{1\baselineskip}
\label{tab:coefficients_xgi_tags_math}
\begin{tabular}{@{}lccc@{}}
\toprule
 & & \multicolumn{2}{c}{RHE-SBM} \\
\cmidrule(lr){3-4}
Statistic & RHEM & Joint ($K^{*} = 2$) & Two-step ($K^{*} = 23$) \\
\midrule
\multicolumn{4}{@{}l}{\emph{Repetition}} \\
Set repetition & $+0.256$ ($0.041$) & $+0.193$ ($0.028$) & $+0.160$ ($0.029$) \\
Subset repetition, order 2 & $+1.167$ ($0.017$) & $+1.341$ ($0.016$) & $+1.022$ ($0.015$) \\
Subset repetition, order 3 & $+1.263$ ($0.054$) & $+1.290$ ($0.054$) & $+1.131$ ($0.052$) \\
Pair recency & $+0.807$ ($0.010$) & $+0.735$ ($0.010$) & $+0.657$ ($0.010$) \\
\addlinespace
\multicolumn{4}{@{}l}{\emph{Activity}} \\
Subset repetition, order 1 & $+0.081$ ($0.037$) & $+0.473$ ($0.038$) & $-0.001$ ($0.038$) \\
Log degree & $+0.091$ ($0.028$) & $-0.086$ ($0.029$) & $+0.887$ ($0.032$) \\
\addlinespace
\multicolumn{4}{@{}l}{\emph{Structure}} \\
Triadic closure & $+0.483$ ($0.022$) & $+0.387$ ($0.023$) & $+0.091$ ($0.024$) \\
Degree assortativity, order 1 & $-0.167$ ($0.024$) & $-0.144$ ($0.024$) & $-0.109$ ($0.024$) \\
Degree assortativity, order 2 & $-0.037$ ($0.015$) & $+0.056$ ($0.015$) & $-0.071$ ($0.015$) \\
\bottomrule
\end{tabular}
\end{table}

\begin{table}[H]
\centering
\small
\renewcommand{\arraystretch}{1.25}
\caption{Coefficients of the history statistics in tags-ask-ubuntu for the RHEM and for the RHE-SBM fitted by two-step estimation ($K^{*} = 44$).
Joint estimation selects $K^{*} = 1$, for which the RHE-SBM reduces to the RHEM.
We report the coefficients and their standard errors (in parentheses) per standard deviation of each statistic.}
\vspace{1\baselineskip}
\label{tab:coefficients_xgi_tags_ubuntu}
\begin{tabular}{@{}lcc@{}}
\toprule
 & & RHE-SBM \\
\cmidrule(lr){3-3}
Statistic & RHEM & Two-step ($K^{*} = 44$) \\
\midrule
\multicolumn{3}{@{}l}{\emph{Repetition}} \\
Set repetition & $-0.097$ ($0.019$) & $-0.113$ ($0.018$) \\
Subset repetition, order 2 & $+1.359$ ($0.036$) & $+0.922$ ($0.035$) \\
Subset repetition, order 3 & $+1.745$ ($0.151$) & $+1.349$ ($0.132$) \\
Pair recency & $+0.356$ ($0.015$) & $+0.261$ ($0.015$) \\
\addlinespace
\multicolumn{3}{@{}l}{\emph{Activity}} \\
Subset repetition, order 1 & $-0.820$ ($0.054$) & $-0.573$ ($0.055$) \\
Log degree & $+1.659$ ($0.031$) & $+2.061$ ($0.036$) \\
\addlinespace
\multicolumn{3}{@{}l}{\emph{Structure}} \\
Triadic closure & $+0.172$ ($0.026$) & $+0.051$ ($0.028$) \\
Degree assortativity, order 1 & $-0.382$ ($0.039$) & $-0.228$ ($0.040$) \\
Degree assortativity, order 2 & $-0.084$ ($0.033$) & $-0.196$ ($0.032$) \\
\bottomrule
\end{tabular}
\end{table}

\begin{table}[H]
\centering
\small
\renewcommand{\arraystretch}{1.25}
\caption{Coefficients of the history statistics in ns-authors for the RHEM and for the RHE-SBM fitted by joint estimation ($K^{*} = 4$) and by two-step estimation ($K^{*} = 5$).
Joint estimation is selected by the held-out log-likelihood in the validation period.
We report the coefficients and their standard errors (in parentheses) per standard deviation of each statistic.}
\vspace{1\baselineskip}
\label{tab:coefficients_nsq2s}
\begin{tabular}{@{}lccc@{}}
\toprule
 & & \multicolumn{2}{c}{RHE-SBM} \\
\cmidrule(lr){3-4}
Statistic & RHEM & Joint ($K^{*} = 4$) & Two-step ($K^{*} = 5$) \\
\midrule
\multicolumn{4}{@{}l}{\emph{Repetition}} \\
Set repetition & $+0.214$ ($0.025$) & $+0.115$ ($0.017$) & $+0.175$ ($0.023$) \\
Subset repetition, order 2 & $+1.361$ ($0.029$) & $+1.640$ ($0.030$) & $+1.291$ ($0.032$) \\
Subset repetition, order 3 & $+0.904$ ($0.019$) & $+0.956$ ($0.018$) & $+0.881$ ($0.018$) \\
Pair recency & $+0.958$ ($0.035$) & $+0.776$ ($0.035$) & $+0.829$ ($0.035$) \\
\addlinespace
\multicolumn{4}{@{}l}{\emph{Activity}} \\
Subset repetition, order 1 & $-1.245$ ($0.040$) & $-0.980$ ($0.046$) & $-1.362$ ($0.045$) \\
Log degree & $+2.544$ ($0.058$) & $+2.075$ ($0.060$) & $+3.068$ ($0.068$) \\
\addlinespace
\multicolumn{4}{@{}l}{\emph{Structure}} \\
Triadic closure & $-1.627$ ($0.044$) & $-1.377$ ($0.048$) & $-1.880$ ($0.048$) \\
Degree assortativity, order 1 & $-0.029$ ($0.017$) & $-0.039$ ($0.018$) & $-0.034$ ($0.017$) \\
Degree assortativity, order 2 & $+0.170$ ($0.025$) & $+0.301$ ($0.025$) & $+0.121$ ($0.026$) \\
\bottomrule
\end{tabular}
\end{table}

\begin{table}[H]
\centering
\small
\renewcommand{\arraystretch}{1.25}
\caption{Coefficients of the history statistics in ns-papers for the RHEM and for the RHE-SBM fitted by joint estimation ($K^{*} = 2$) and by two-step estimation ($K^{*} = 20$).
Two-step estimation is selected by the held-out log-likelihood in the validation period.
We report the coefficients and their standard errors (in parentheses) per standard deviation of each statistic.}
\vspace{1\baselineskip}
\label{tab:coefficients_nsp2}
\begin{tabular}{@{}lccc@{}}
\toprule
 & & \multicolumn{2}{c}{RHE-SBM} \\
\cmidrule(lr){3-4}
Statistic & RHEM & Joint ($K^{*} = 2$) & Two-step ($K^{*} = 20$) \\
\midrule
\multicolumn{4}{@{}l}{\emph{Repetition}} \\
Set repetition & $+1.213$ ($0.197$) & $+0.641$ ($0.158$) & $+1.075$ ($0.194$) \\
Subset repetition, order 2 & $+1.465$ ($0.034$) & $+1.802$ ($0.038$) & $+1.237$ ($0.039$) \\
Subset repetition, order 3 & $+1.269$ ($0.030$) & $+1.337$ ($0.032$) & $+1.231$ ($0.031$) \\
Pair recency & $+0.750$ ($0.018$) & $+0.601$ ($0.019$) & $+0.662$ ($0.019$) \\
\addlinespace
\multicolumn{4}{@{}l}{\emph{Activity}} \\
Subset repetition, order 1 & $-1.006$ ($0.034$) & $-0.937$ ($0.037$) & $-1.055$ ($0.040$) \\
Log degree & $+1.402$ ($0.028$) & $+1.245$ ($0.030$) & $+1.612$ ($0.035$) \\
\addlinespace
\multicolumn{4}{@{}l}{\emph{Structure}} \\
Triadic closure & $-0.952$ ($0.022$) & $-0.716$ ($0.024$) & $-0.881$ ($0.026$) \\
Degree assortativity, order 1 & $-0.154$ ($0.025$) & $-0.180$ ($0.028$) & $-0.164$ ($0.027$) \\
Degree assortativity, order 2 & $-0.068$ ($0.028$) & $+0.110$ ($0.029$) & $-0.148$ ($0.029$) \\
\bottomrule
\end{tabular}
\end{table}

\begin{table}[H]
\centering
\small
\renewcommand{\arraystretch}{1.25}
\caption{Coefficients of the history statistics in ns-institutions for the RHEM and for the RHE-SBM fitted by two-step estimation ($K^{*} = 6$).
Joint estimation selects $K^{*} = 1$, for which the RHE-SBM reduces to the RHEM.
We report the coefficients and their standard errors (in parentheses) per standard deviation of each statistic.}
\vspace{1\baselineskip}
\label{tab:coefficients_nsi2}
\begin{tabular}{@{}lcc@{}}
\toprule
 & & RHE-SBM \\
\cmidrule(lr){3-3}
Statistic & RHEM & Two-step ($K^{*} = 6$) \\
\midrule
\multicolumn{3}{@{}l}{\emph{Repetition}} \\
Set repetition & $+0.158$ ($0.021$) & $+0.145$ ($0.020$) \\
Subset repetition, order 2 & $+0.475$ ($0.027$) & $+0.373$ ($0.028$) \\
Subset repetition, order 3 & $+0.162$ ($0.012$) & $+0.163$ ($0.012$) \\
Pair recency & $+0.289$ ($0.017$) & $+0.274$ ($0.017$) \\
\addlinespace
\multicolumn{3}{@{}l}{\emph{Activity}} \\
Subset repetition, order 1 & $-1.198$ ($0.065$) & $-0.931$ ($0.066$) \\
Log degree & $+1.254$ ($0.061$) & $+1.402$ ($0.068$) \\
\addlinespace
\multicolumn{3}{@{}l}{\emph{Structure}} \\
Triadic closure & $+0.697$ ($0.049$) & $+0.426$ ($0.060$) \\
Degree assortativity, order 1 & $-0.160$ ($0.021$) & $-0.119$ ($0.021$) \\
Degree assortativity, order 2 & $-0.229$ ($0.023$) & $-0.249$ ($0.023$) \\
\bottomrule
\end{tabular}
\end{table}

\renewcommand{\refname}{Supplementary References}

\end{document}